\documentclass[superscriptaddress,aps,pra,amsfonts,notitlepage,onecolumn,nofootinbib,12pt]{revtex4-2}

\usepackage{xcolor,graphicx}
\usepackage{breqn,amsmath,amssymb}
\usepackage{mathtools}
\usepackage{enumerate}

\usepackage{booktabs}
\usepackage{makecell}
\usepackage{comment}

\usepackage{subcaption}

\usepackage[T1]{fontenc}
\usepackage{natbib,hyperref}
\usepackage{bookmark}

\usepackage{mathtools}

\usepackage{centernot}

\usepackage[utf8]{inputenc}

\definecolor{linkcolor}{HTML}{799B03}
\definecolor{urlcolor}{HTML}{799B03}
\usepackage[english]{babel}
\usepackage{amsmath, amsthm, amsfonts, amssymb,amscd}
\usepackage[all]{xy}
\usepackage{graphicx}
\usepackage{import}
\usepackage{xifthen}
\usepackage{float}
\usepackage{transparent}
\usepackage{multirow}
\usepackage{cellspace}
\usepackage{colortbl}
\usepackage{bbm}
\usepackage{mathrsfs}
\usepackage{csquotes}
\usepackage{natbib}

\graphicspath{{pic/}}
\def\[{\begin{equation}}
\def\]{\end{equation}}

\DeclareUnicodeCharacter{0301}{`}

\makeatletter
\let\cat@comma@active\@empty
\makeatother

\usepackage{IEEEtrantools}
\numberwithin{equation}{section}

\begin{document}

\title{Disformal transformations of scalar--vector--tensor theories}

\author{S. Mironov}
\email{sa.mironov\_1@physics.msu.ru}
\affiliation{Institute for Nuclear Research of the Russian Academy of Sciences, 117312 Moscow}
\affiliation{Institute for Theoretical and Mathematical Physics,
MSU, 119991 Moscow, Russia}
\affiliation{NRC, "Kurchatov Institute", 123182, Moscow, Russia}

\author{A. Shtennikova}
\email{shtennikova@inr.ru}
\affiliation{Institute for Nuclear Research of the Russian Academy of Sciences, 117312 Moscow}
\affiliation{Institute for Theoretical and Mathematical Physics,
MSU, 119991 Moscow, Russia}

\author{P. Petrov}
\affiliation{Cosmology, Gravity, and Astroparticle Physics Group, Center for Theoretical Physics of the Universe, Institute for Basic Science (IBS), Daejeon, 34126, Korea}

\author{M. Valencia-Villegas}
\email{mvalenciavillegas@itmp.msu.ru}
\affiliation{Institute for Theoretical and Mathematical Physics,
MSU, 119991 Moscow, Russia}
\affiliation{Institute for Nuclear Research of the Russian Academy of Sciences, 117312 Moscow}

\begin{abstract}
We consider the most general parity-even, $U(1)$-invariant
class of scalar-vector-tensor theories  known to date,  which are quadratic in the electromagnetic
field strength and yielding second-order equations of motion.
We show that this class is not closed under disformal
transformations of the metric. Furthermore, we show the explicit relations between these theories to frozen-dilaton Kaluza--Klein reductions of five-dimensional Horndeski and Beyond Horndeski (BH) theories. Finally, we revisit BH theories with a disformally coupled photon that satisfy the gravitational-wave decay constraints for perturbations about FLRW. Besides the known BH branch that can be mapped to a Brans--Dicke-type theory with a conformally coupled photon, we identify two previously unnoticed branches. They are genuine BH theories which have no regular map to Brans--Dicke with a conformally coupled photon. Nevertheless, we show that one necessarily exhibits tensor and vector gradient instabilities, while the other has vanishing tensor and vector kinetic terms in the quadratic action.
\end{abstract}

	
\def\thefootnote{\arabic{footnote}}
\setcounter{footnote}{0}



\maketitle

\makeatletter
\def\l@subsection#1#2{}
\def\l@subsubsection#1#2{}
\makeatother

\tableofcontents


\section{Introduction}
\label{sec:Introduction}

The encounter of two different metrics is common in nearly every theory with a derivative self--interacting scalar. For instance, the equation of motion of a $k$-essence field with first-derivative self-interactions determines cones of influence that generically differ from those of the gravitational metric \footnote{More precisely, the principal symbol of the second-order partial differential equation for the scalar field determines  characteristic surfaces, which are generated by null geodesics of the effective metric \cite{Courant2}.} \cite{Courant2,Babichev:2007dw,Sawicki:2024ryt}. Thus, if the theory has any derivative self--interactions, a joint study of the effective and the gravitational metrics is necessary. This is  all the more relevant as additional matter fields are added into the theory, since different degrees of freedom may have distinct cones of influence \cite{Bekenstein:1992pj}. Higher derivative Scalar--Vector--Tensor (SVT) theories are a clear example. The general aim of this work is to study a broad class of SVT theories, focusing on how different Lagrangians
within this class are related by invertible 
transformations of the gravitational metric. These   apparently different Lagrangians  describe the same physics, but in terms of
different field variables and their associated effective metrics.

 Of particular importance are disformal relations between metrics of the form
\begin{equation}
\bar{g}_{\mu\nu}=C(\phi)\;g_{\mu\nu}+D(\phi,\;X)\;\phi_{;\mu}\phi_{;\nu}\;,\label{eqn:disformalTildeMetric}
\end{equation}
 where we have introduced the notation ${X}=-\frac{1}{2}{g}^{\mu\nu}\phi_{;\mu}\phi_{;\nu}$ and  $\phi_{;\mu}=\nabla_\mu\phi$.  Such a relation was initially studied by Bekenstein \cite{Bekenstein:1992pj}. As explained in Ref.~\cite{Bekenstein:1992pj}, in the same line of thought as one can understand a conformal transformation---with $D=0$--- as a local change of units of length by the same factor in all directions, preserving angles; a disformal transformation can be understood by adding a precission to the latter: the change of units of length {\it in the direction of $\partial_
\mu \phi$ is different from the other directions} \cite{Bekenstein:1992pj}.

The difference between the metric to which matter couples---the {\it physical geometry} \cite{Bekenstein:1992pj}---and the metric dictating the geometry of spacetime itself---the {\it gravitational} metric--- can play a decisive role in modern investigations in modified gravity \cite{Bettoni:2013diz,Minamitsuji:2014waa,Tsujikawa:2014uza,Brax:2014vva,Brax:2015hma,Watanabe:2015uqa,Fujita:2015ymn,Motohashi:2015pra,Domenech:2015hka,BenAchour:2016cay,Papadopoulos:2017xxx,Domenech:2018vqj,Chiba:2020mte,Babichev:2021bim,Takahashi:2021ttd,Golovnev:2022jts,Takahashi:2022mew,Babichev:2024eoh,Gorji:2026lwk, Mironov:2022ffa}. A direct example is the speed at which the graviton and other perturbations propagate. GW170817~\cite{LIGOScientific:2017vwq} and
GRB~170817A~\cite{Goldstein:2017mmi,Savchenko:2017ffs} constrain the
relative speeds of gravitational waves and photons. A joint analysis gives
$-3\times10^{-15}\leq c_g/c-1\leq7\times10^{-16}$ under its
assumptions on the relative emission time \cite{LIGOScientific:2017zic}. For minimally coupled
photons this bound constrains a broad class of scalar--tensor theories
\cite{Bettoni:2016mij,Ezquiaga:2017ekz,Sakstein:2017xjx,Baker:2017hug,Creminelli:2017sry,Langlois:2017dyl}. This event highlights that, in the age of multi-messenger astronomy, one cannot study modifications to the gravitational metric while ignoring the physical metric to which matter couples. With this in mind, we consider Scalar--Vector--Tensor  theories (SVT) theories and the disformal relations between them.

Various types of SVT theories have been considered in the literature, where not only the scalar couples nonminimally to the metric, but also to a $U(1)$ gauge invariant vector \cite{Horndeski:1976gi,Buchdahl:1979wi,Mueller-Hoissen:1987nvb,Esposito-Farese:2009wbc,Golovnev:2008cf,BeltranJimenez:2008iye,Deffayet:2013tca,Heisenberg:2018acv,Heisenberg:2014rta,Heisenberg:2018acv,Petrov:2018xtx,Colleaux:2023cqu,Colleaux:2024ndy,Colleaux:2025vtm,Mironov:2024idn,Mironov:2024umy,Mironov:2024wbx,MironovNew,Mironov:2025dzz,Gorji:2025lqr}. As their systematic formulation is challenging (See {\it e.g.} \cite{Colleaux:2023cqu,Colleaux:2024ndy,Colleaux:2025vtm,Gorji:2025lqr}) a few different avenues of construction with very different looking theories has emerged. This is due in part to complications by the No--Go theorem for $U(1)$ vector Galileons (without scalars) \cite{Deffayet:2013tca}. Also due to the large amount of possible terms and the identities that can relate them. With this study we intend to bridge some of the latter seemingly different theories.

To that end, in Section \ref{sec:confDisf Transformation of SVT} we consider one of the largest SVT Lagrangians constructed to date that leads to second order equations of motion Ref.~\cite{Heisenberg:2018acv}, given in Eqn.~\eqref{eqn:svt initial}. We take conformal/ disformal transformations of the metric---of the form Eqn.~\eqref{eqn:disformalTildeMetric}---in this theory. An equivalent theory with higher order equations of motion is obtained.  Nevertheless, it has the same number of propagating degrees of freedom as the seed SVT theory on every regular branch of the transformation. Namely, we first show that this large SVT is not closed under conformal/ disformal transformation of the metric.

The latter two SVT theories---the seed theory and its disformally transformed version--- hold a similar relation as Horndeski theory holds to Beyond Horndeski (BH)   \cite{Zumalacarregui:2013pma,Gleyzes:2014qga,Gleyzes:2014dya}. Thus, we denote the theory obtained by a conformal/ disformal transformation of Eqn.~\eqref{eqn:svt initial} as Beyond SVT theories, $L_{\text{bSVT}}$. This new Lagrangian is summarized below, in Eqn.~\eqref{eqnSummary:svt final}. And their derivation is given in Section \ref{sec:confDisf Transformation of SVT}.

Let us spell out the initial, seed Lagrangian for our study. We consider the SVT theory given by  \cite{Heisenberg:2018acv},
\begin{align}
     S_{\text{SVT}}&=\int\sqrt{-g}\;L_{\text{SVT}}=\int\sqrt{-g}\;( L_{0}+L_{1}+L_{2}) \label{eqn:svt initial}
\end{align}
where each $L_n$ piece contains  $\mathcal{O}\left((\nabla\nabla\phi)^n\right)$ terms, and is self-consistently free of Ostrogradsky ghosts; with 
\begin{align}
    L_{0}&= -\frac{1}{4}g_0\; F_{\mu\nu}F^{\mu\nu}+g_2\;F^{\mu}{}_{\rho}F^{\nu\rho}\phi_{;\mu}\phi_{;\nu}\label{eqn:g0Lagrangian}\\
      &\nonumber\\
    L_{1}&=w_1\; \tilde{F}^{\mu}{}_{\rho}\tilde{F}^{\nu\rho}\;\phi_{;\mu\nu}+w_2\;\tilde{F}^{\mu\rho}\tilde{F}^{\nu\sigma}\;\phi_{;\rho}\;\phi_{;\sigma}\;\phi_{;\mu\nu}\\
      &\nonumber\\
       L_{2}&=     \left(w_3\;R_{\mu\rho\nu\sigma}+w_{3,{X}}\;\phi_{;\mu\rho}\phi_{;\nu\sigma}\right)\tilde{F}^{\mu\nu}\tilde{F}^{\rho\sigma}\;.\label{eqn:w3Lagrangian}
\end{align}

We consider only the parity-even, $U(1)$-invariant seed in
Eq.~\eqref{eqn:svt initial}, restricted to terms quadratic in
$F_{\mu\nu}$. The classification of Ref.~\cite{Gorji:2025lqr} covers
the terms through $L_1$ under its derivative assumptions. Completeness
at the order of $L_2$ remains open.  In $L_2$ we use the corrected coefficients in Eq.~(34) of
Ref.~\cite{Babichev:2024kfo}, expressed in our convention for $X$.
Equation~(7) of Ref.~\cite{Heisenberg:2018acv} also allows an independent
function $\tilde f_4(\phi)$ in the Hessian coefficient, which we do not consider here, as it produces higher order equations of motion for the metric.  
We use mostly plus signature,
$F_{\mu\nu}=\partial_\mu A_\nu-\partial_\nu A_\mu$, and
$\tilde F^{\mu\nu}=\epsilon^{\mu\nu\rho\sigma}F_{\rho\sigma}/2$.
The functions $g_0,g_2,w_1,w_2,w_3$ depend on $(\phi,X)$, and a comma
denotes partial differentiation.

In Section~\ref{sec FLRW bSVT} we study tensor and transverse vector
perturbations of $L_{bSVT}$ on spatially flat FLRW backgrounds. Within the disformal
images of the Horndeski--SVT seed considered there, equality of the two
speeds on arbitrary FLRW backgrounds still requires $G_{5,X}=0$ in the
seed frame.

In Section \ref{sec:general SVT and KK} we spell out the exact relation between KK compactifications of ST theories  shown in Refs.~\cite{Mironov:2024idn,Mironov:2024umy,Mironov:2024wbx,Mironov:2025dzz} and BH theories with a conformally coupled scalar to the vector---this study extends the investigations in \cite{Babichev:2024kfo}. We will use the notation {\it conformally coupled scalar} when the coupling between the scalar and the vector is of the form $f(\phi,X)\;F_{\mu\nu}F^{\mu\nu}$. This, to contrast with {\it disformally coupled scalars}, where the coupling to the vector is of the form $f(\phi,X)(F_{\mu\nu}\partial^{\mu}\phi)^2$, or their higher derivative generalizations (See \cite{Brax:2014vva,Brax:2015hma}). The latter  are, for instance, typical of the KK compactifications of ST theories \cite{Mironov:2024idn,Mironov:2024umy,Mironov:2024wbx,Mironov:2025dzz}.

In Section~\ref{sec Branches with GW decay} we study a quadratic
BH family of theories with equal tensor and photon speeds on a FLRW background and with the
leading graviton decay into scalars suppressed
\cite{Creminelli:2018xsv,Babichev:2024kfo,Mironov:2024wbx}. A quadratic BH theory with $F_4(\phi,X)=\frac{G_4-2\;X\;G_{4,X}}{4\;X^2}+\frac{K_4(\phi)}{4\;X^2\;G_4}$. 
On the $G_4>0$ branch with timelike scalar gradient, a regular local map
to a Brans--Dicke type theory is possible, only if $K_4<0$ and
$G_4-2XG_{4,X}\ne0$ \cite{Babichev:2024kfo}. Some relevant properties of the branches  with $K_4\geq 0$ were not known before in the literature: If $K_4\geq 0$ these BH theories cannot be mapped to a Brans--Dicke type theory by a regular conformal/ disformal transformation of the form Eqn.~\eqref{eqn:disformalTildeMetric}. Yet they also satisfy the GW decay constraints of Ref. \cite{Creminelli:2018xsv}. Nevertheless, we also show that if the BH theory has positive  $K_4$, the cosmological background necessarily suffers a gradient instability against the tensor and vector perturbations. While in the BH theory with $K_4=0$ both quadratic kinetic terms vanish.

In Section \ref{sec:Conclusion} we summarize our results.

In the Appendix~\ref{secapp connection KK SVT} we use four-dimensional
identities to express a large set of SVT couplings shown in Ref.~\cite{Mironov:2025dzz} in the basis of Eqn.~\eqref{eqn:svt initial}; thus, helping to bridge seemingly different SVT theories; at least in four dimensions. 

\subsection{Summary of Beyond SVT}

The Conformal/ Disformal transformation of the SVT theory in Eqns.~\eqref{eqn:svt initial}-\eqref{eqn:w3Lagrangian} can be written as,
\begin{align}
     L_{\text{bSVT}}&= L_{\text{SVT}}+L_{d\;1}+L_{d\;2} \label{eqnSummary:svt final}
\end{align}
where $L_{d\;1}$ and $L_{d\;2}$ are the higher derivative Lagrangians produced by the transformation of $L_1$ and $L_2$.  $L_{d\;1}$ receives contributions from the latter two, while $L_{d\;2}$ receives contributions only from $L_2$.  They take the form,
\begin{align}
    L_{d\;1}&= w_0(\phi , X)\; \tilde{F}^{\alpha \zeta } \tilde{F}_{\zeta \beta}  \phi_{;\alpha} \phi^{;\gamma} (2\;X \phi^{;\beta}_{;\gamma} + \tfrac{1}{2} \phi^{;\beta} \phi_{;\delta\gamma} \phi^{;\delta})\;,\label{eqn:d1 Lagrangian}
\end{align}
\begin{align}
     L_{d\;2}&=w_4(\phi , X) \bigl(\tilde{F}^{\alpha \delta } \tilde{F}^{\gamma \zeta }{}_{;\delta}\; \phi_{;\alpha} \phi^{;\beta} \phi_{;\gamma}  \phi_{;\zeta\beta} + \tilde{F}^{\alpha \beta } \tilde{F}^{\gamma \delta } \phi_{;\delta\beta} (X \phi_{;\gamma\alpha} + \phi_{;\alpha} \phi_{;\zeta\gamma} \phi^{;\zeta})\bigr)\nonumber\\
     &+w_5(\phi , X)\;\tilde{F}^{\alpha \beta } \tilde{F}^{\gamma \delta } \; \Bigl(2 X^2 \phi_{;\gamma\alpha} \phi_{;\delta\beta} + \phi_{;\alpha} \phi_{;\zeta} \bigl(4 X \phi_{;\gamma}^{;\zeta} \phi_{;\delta\beta} + \phi_{;\gamma} (- \phi^{;\zeta}_{;\beta} \phi_{;\nu\delta} + \phi_{;\delta\beta}\phi_{;\nu}{}^{;\zeta}) \phi^{;\nu} \bigr)\Bigr)\;.\label{eqn:d2 Lagrangian}
\end{align}

Introduce $r(\phi,X)=D_{,X}/C$. The three new coefficients satisfy
\begin{equation}
 w_0=r w_1,\qquad w_4=-r w_3,\qquad
 w_5=\frac{r\bigl(Xr w_3-w_{3,X}\bigr)}{1+2X^2r}.
 \label{eqn:relation w0w4w5}
\end{equation}
These relations also apply at $w_3=0$. The transformed action preserves
$U(1)$ gauge invariance. It generally leads to higher-order field equations, as can be verified on general backgrounds. Nevertheless, on the regular branch defined
in Eq.~\eqref{eq:svt-regular-branch}, the complete transformed action
propagates the same number of degrees of freedom as the seed theory. 

Let us see a possible way to couple $S_{bSVT}$ to additional matter:  Consider a canonical matter scalar $\chi$ minimally coupled to
$g_{\mu\nu}$. On an invertible branch, the inverse transformation
expresses $g_{\mu\nu}$ algebraically in terms of $\bar g_{\mu\nu}$,
$\phi$ and $\partial_\mu\phi$. In the seed frame the matter Lagrangian
therefore contains at most first derivatives of $\phi$ and $\chi$ and
no derivatives of $\bar g_{\mu\nu}$. The full field equations remain
at most second order, so the coupling introduces no additional
Ostrogradsky degree of freedom.  It would be interesting to determine the conditions under which more general matter fields can be coupled to $L_{bSVT}$  without spoiling the second-class constraint structure responsible for eliminating the Ostrogradsky mode, particularly the existence of the relevant primary constraints and their secondary counterparts (See for instance \cite{Deffayet:2020ypa}).

\section{Beyond SVT theories}\label{sec:confDisf Transformation of SVT}

In this section we consider the transformation of the SVT theory in  Eqns.~\eqref{eqn:svt initial}-\eqref{eqn:w3Lagrangian} under the conformal/ disformal transformation of the metric of the form Eqn.~\eqref{eqn:disformalTildeMetric}. A proof of generality of this SVT has not been given yet including up to $L_2$. Its generality up to $L_1$ was proven in \cite{Gorji:2025lqr}. 

To be precise, we begin with the theory \eqref{eqn:svt initial} written in terms of the barred metric $\bar{g}_{\mu\nu}$. We then apply a passive transformation to the barred metric using Eqn.~\eqref{eqn:disformalTildeMetric}
\begin{equation}
\bar{g}_{\mu\nu}=C(\phi)\;g_{\mu\nu}+D(\phi,\;X)\;\phi_{;\mu}\phi_{;\nu} \nonumber
\end{equation}
re-expressing everywhere $\bar{g}_{\mu\nu}$ in terms of the unbarred metric $g_{\mu\nu}$ and the gradients of the scalar field. This simply yields the same theory written in terms of a different set of fields:

\begin{equation}
\bar{S}_{SVT}(\bar{g}_{\mu\nu};\,A_{\mu};\,\phi)=S_{SVT}(\bar{g}_{\mu\nu}=C(\phi)\;g_{\mu\nu}+D(\phi,\;X)\;\phi_{;\mu}\phi_{;\nu}\;;\,A_{\mu};\,\phi)\;,\label{eqn:equivalence Of theories}
\end{equation} 
where a bar denotes quantities evaluated with respect to the metric $\bar{g}$. To be clear, $X$ is computed with $g^{\mu\nu}$, and we define
\begin{align}
    \bar{X}=-\frac{1}{2}\bar{g}^{\mu\nu}\phi_{,\mu}\phi_{,\nu}=\frac{X}{C(\phi)-2X\;D}\;.\label{eqn: Xbar}
\end{align}
As the determinant of the barred metric will be a recurrent expression, let us from now on take the notations
\begin{equation}
    j:= C-2\;X\;D,\;~~~~~~~~~K:= C+2X^2D_{,X}
\end{equation}
Because the action $\bar{S}_{SVT}$ contains higher derivatives of the scalar and the metric, the theory on the right-hand side of \eqref{eqn:equivalence Of theories} will not generally yield second-order equations of motion for the new set of fields. Nevertheless, as long as the transformation in Eqn.~\eqref{eqn:disformalTildeMetric} is invertible, namely, as long as the Jacobian of the transformation is nonzero \cite{Bekenstein:1992pj,Zumalacarregui:2013pma}
\begin{equation}
    \left\vert\frac{\partial \bar{g}_{\mu\nu}}{\partial {g}_{\alpha\beta}}\right\vert\neq0
\end{equation}
the difference between $\bar{S}_{SVT}$ and $S_{SVT}$ is simply a matter of which fields we choose to regard as fundamental, either $\bar{g}$ or $g$; and in particular, {\it the number of degrees of freedom must be the same in both theories, without risk of introducing an Ostrogradsky ghost}. Indeed, the absence of an additional Ostrogradsky degree of freedom in $\bar{S}_{SVT}$ translates directly into constraints in ${S}_{SVT}$ (see, for instance, \cite{Gleyzes:2014dya,Mironov:2022ffa}). For this reason, from now on we refer to the theory on the right-hand side of \eqref{eqn:equivalence Of theories} as a beyond SVT theory, $S_{bSVT}$.

The essential point below will be that $S_{bSVT}$ cannot be written in the form of Eqns.~\eqref{eqn:svt initial}-\eqref{eqn:w3Lagrangian} by a simple redefinition of the scalar functions $\bar{g}_i,\;\bar{w}_j$. In other words, $S_{SVT}$ is not closed under generic $X$-dependent
 disformal transformations,  $D_{,X}\neq0$.

\subsection{Transformation of basic blocks}

 It is convenient to show how the basic blocks in the action $\bar{S}_{SVT}$  transform when written in terms of the metric $g_{\mu\nu}$ with the Eqn.~\eqref{eqn:disformalTildeMetric}.

As usual, the determinant of the metric transforms as
\begin{equation}
    \text{det}(\bar{g})=C^3\;j\;\text{det}({g})\;,
\end{equation}
which can be readily checked in coordinates where the cosmological scalar satisfies $\partial_\mu\phi=\delta_\mu^0$. Furthermore, the inverse of the metric $\bar{g}^{\mu\nu}$ can be written as,
\begin{equation}
    \bar{g}^{\mu\nu}=\frac{g^{\mu\nu}}{C}-\frac{D}{C\;j}\phi^{;\mu}\phi^{;\nu}\;.
\end{equation}

We work on a local branch satisfying
\begin{equation}
 C>0,\qquad j=C-2XD>0,\qquad K=C+2X^2D_{,X}\ne0 .
 \label{eq:svt-regular-branch}
\end{equation}
The first two conditions preserve the metric signature. At fixed $\phi$,
$\partial\bar X/\partial X=K/j^2$, so the last condition gives a local
inverse $X=X(\phi,\bar X)$.

Furthermore, the Christoffel connection and the Riemann tensor transform as 
\begin{equation}
    \begin{array}{cc}
        \bar{\Gamma}^\rho_{\mu\nu}={\Gamma}^\rho_{\mu\nu}+\Delta^\rho{}_{\mu\nu}\;, & \bar{R}^\rho{}_{\sigma\mu\nu}={R}^\rho{}_{\sigma\mu\nu}+\nabla_{\mu} \Delta^\rho{}_{\nu\sigma}-\nabla_{\nu} \Delta^\rho{}_{\mu\sigma}+\Delta^\rho{}_{\mu\lambda}\Delta^\lambda{}_{\nu\sigma}-\Delta^\rho{}_{\nu\lambda}\Delta^\lambda{}_{\mu\sigma}\;,
    \end{array}\label{Eqn: riemann Barred}
\end{equation}
where $\Delta$ is a tensor, as it is the difference of two connections. It takes the form

\begin{dmath}
 \Delta^\alpha{}_{\beta\gamma}=\frac{1}{2\;C\;j} \Bigg( D\; \Bigl(- \phi {}_{;\beta } \phi {}_{;\gamma } (2 X \phi {}^{;\alpha }{}_{;\delta } \phi {}^{;\delta } + \phi {}^{;\alpha } \phi {}^{;\zeta } \phi {}_{;\zeta }{}_{;\eta } \phi {}^{;\eta }) D_{,X} - 2 \bigl(\delta^{\alpha }{}_{\gamma } X \phi {}_{;\beta } + (\delta^{\alpha }{}_{\beta } X + \phi {}^{;\alpha } \phi {}_{;\beta }) \phi {}_{;\gamma }\bigr) C_{,\phi}\Bigr) + C\; \Bigl(2 D\; \phi {}^{;\alpha } \phi {}_{;\beta }{}_{;\gamma } + \bigl(- \phi {}^{;\alpha } \phi {}_{;\gamma } \phi {}_{;\beta }{}_{;\delta } + \phi {}_{;\beta } (\phi {}_{;\gamma } \phi {}^{;\alpha }{}_{;\delta } -  \phi {}^{;\alpha } \phi {}_{;\gamma }{}_{;\delta })\bigr) \phi {}^{;\delta } D_{,X} + (- g_{\beta \gamma } \phi {}^{;\alpha } + \delta^{\alpha }{}_{\gamma } \phi {}_{;\beta } + \delta^{\alpha }{}_{\beta } \phi {}_{;\gamma }) C_{,\phi} + \phi {}^{;\alpha } \phi {}_{;\beta } \phi {}_{;\gamma } D_{,\phi}\Bigr)\Bigg)\;.\label{eqn: Delta}
\end{dmath}

Furthermore, with the inverse of  Eqn.~\eqref{eqn: Xbar} for ${X}={X}(\phi,\bar{X})$ one obtains,
\begin{align}
    \frac{\partial X}{\partial \bar{X}}\Big\vert_\phi &=\frac{j^2}{K}\;.\label{eqn: jac}\\
    \frac{\partial X}{\partial \phi}\Big\vert_{\bar{X}} &=\frac{X\;j_{,\phi}}{K}\;,\label{eqn: jacPhi}
\end{align}
where we have defined $j_{,\phi}=:C_{,\phi}-2\;X\;D_{,\phi}$ as the differentiation of $j$ keeping $X$ constant\footnote{These relations seem confusing at first sight because usually one refers to the kinetic term and $\phi$ as independent. Nevertheless, this impression is tied to considering the barred metric in the definition of $\bar{X}$ as an independent field. The disformal transformation, where the metric in the definition of $X$ depends on $\phi$, makes automatic these relations, which will be of use below.} (cf.  keeping $\bar{X}$ constant on the left hand side of Eqn.~\eqref{eqn: jacPhi}).

Finally, let us note the transformation of the field strength and its dual,
\begin{equation}
    \begin{array}{cc}
        \bar{F}_{\mu\nu}=F_{\mu\nu}\;,~~~~~~~~ & \bar{\tilde{F}}^{\mu\nu}=\frac{\tilde{F}^{\mu\nu}}{C^{\frac{3}{2}}\sqrt{j}}\;,
    \end{array}\label{eqn: transf F Fdual}
\end{equation}
\begin{equation}
\bar F^{\mu\nu}=\bar g^{\mu\alpha}\bar g^{\nu\beta}F_{\alpha\beta}
 =\frac{1}{C^2}\left[F^{\mu\nu}+\frac{D}{j}
 \left(\phi^{;\mu}F^{\nu\rho}\phi_{;\rho}
 -\phi^{;\nu}F^{\mu\rho}\phi_{;\rho}\right)\right].
\end{equation}

\subsection{Transformation of the lower derivative SVT Lagrangians}
Similar as in Horndeski theory (See e.g. \cite{Bettoni:2013diz,Gleyzes:2014qga}), the disformal transformations of the terms in the Lagrangian with higher powers of the second derivatives of the scalar will generally contribute to the Lagrangians with lower powers of  $\nabla\nabla\phi$. This can be easily noted from the transformation of the second derivatives of the scalar
\begin{equation}
     \bar{\phi}_{;\nu\mu}={\phi}_{;\nu\mu}-\Delta^{\rho}{}_{\mu\nu}\;\phi_{;\rho}\label{eqn: transf ddphi}
\end{equation}
where we introduced the notation $ \bar{\phi}_{;\nu\mu}=\bar{\nabla}_\mu\bar\nabla_\nu\phi$, where, in accordance with the bar notation, $\bar{\nabla}$ is defined by $\bar{\nabla}_\mu\bar{g}_{\nu\rho}=0$ with the torsionless Christoffel connection computed with the barred metric. From the equation for $\Delta$, \eqref{eqn: Delta} --- specifically, due to the terms proportional to $C_{,\phi}$ and $D_{,\phi}$--- we notice that the transformation of  $\bar{\phi}_{;\nu\mu}$, the second term in the rhs of Eqn.~\eqref{eqn: transf ddphi}, contains terms without second derivatives of the scalar in the Lagrangian. As a consequence, we can expect that the transformation of $L_2$ will contribute to $L_1$ and $L_0$. While the transformation of $L_1$ will contribute to $L_0$ only. Therefore, it is convenient to start with the transformation of $L_2$ and identify the transformation $\bar{w}_3(\phi,\;\bar{X})\rightarrow w_3(\phi,\;X)$ in terms of $C$ and $D$. Then proceed sequentially with $L_1$ and $L_0$, to obtain $\bar{w}_1\rightarrow w_1$ and so on, in terms of $C,\;D,\;C_{,\phi}$ and $D_{,\phi}$, as well as the  previously transformed scalar functions. 

To avoid confusion, let us explicitly write the {\it seed} theory: The starting theory, in terms of the barred metric, which will be conformally/disformally transformed using Eqn.~\eqref{eqn:disformalTildeMetric}, can be written as $$\int \text{d}^4x\sqrt{-\bar{g}}\;(L_{0}+L_{1}+L_{2})\;,$$ with,
\begin{align}
    L_{0}&= -\frac{1}{4}\bar{g}_0\;\bar{F}_{\mu\nu}\bar{F}^{\mu\nu}+\bar{g}_2\;\bar{F}^{\mu}{}_{\rho}\bar{F}^{\nu\rho}\phi_{;\mu}\phi_{;\nu}\\
      &\nonumber\\
    L_{1}&=\bar{w}_1\; \bar{\tilde{F}}^{\mu}{}_{\rho}\bar{\tilde{F}}^{\nu\rho}\;\bar\phi_{;\mu\nu}+\bar{w}_2\;\bar{\tilde{F}}^{\mu\rho}\bar{\tilde{F}}^{\nu\sigma}\;\phi_{;\rho}\;\phi_{;\sigma}\;\bar\phi_{;\mu\nu}\\
      &\nonumber\\
       L_{2}&=     \left(\bar{w}_3\;\bar{R}_{\mu\rho\nu\sigma}+\bar{w}_{3,\bar{X}}\;\bar\phi_{;\mu\rho}\bar\phi_{;\nu\sigma}\right)\bar{\tilde{F}}^{\mu\nu}\bar{\tilde{F}}^{\rho\sigma}\;.\label{eqn:w3LagrangianBarred}
\end{align}
where the barred field strength $\bar{{F}}$ and its dual tensor $\bar{\tilde{F}}$ in terms of the unbarred metric were given in Eqn.~\eqref{eqn: transf F Fdual}.

\subsubsection{Transformation of $L_2$}

Using the transformation of the Riemann tensor Eqn.~\eqref{Eqn: riemann Barred} and the metric determinant, we first define the term proportional to $\int \text{d}^4x\sqrt{-{g}}\;{R}_{\mu\rho\nu\sigma}\;{\tilde{F}}^{\mu\nu}{\tilde{F}}^{\rho\sigma}$ in the action, as the new unbarred scalar potential
\begin{equation}
       w_3(\phi,X) =\frac{\bar{w}_3\left(\phi,\;\frac{X}{j}\right)}{C^{1/2}\;\;j^{1/2}}\;,
\end{equation}
which, let us stress, is a function of unbarred $X$. Let us also recall that under the present transformation it is clear that  $\bar{X}=\bar{X}(\phi,X)$ or equivalently $X=X(\phi,\bar{X})$ inverting Eqn.~\eqref{eqn: Xbar}. Now, with Eqns.~\eqref{eqn: jac},~\eqref{eqn: jacPhi} we obtain
\begin{equation}
\bar{w}_{3,\bar{X}}\Big\vert_\phi=\frac{\partial X(\phi,\bar{X})}{\partial \bar{X}}\Big\vert_\phi\;\frac{\partial}{\partial X}\left(C^{1/2}\;\;j^{1/2}\;w_3(\phi,X)\right)\Big\vert_\phi\;,
\end{equation}
and similarly 
\begin{equation}
\bar{w}_{3,\phi}\Big\vert_{\bar{X}}=\left(\frac{\partial}{\partial \phi}+\frac{\partial X(\phi,\bar{X})}{\partial \phi}\Big\vert_{\bar{X}}\;\frac{\partial}{\partial X}\right)\left(C^{1/2}\;\;j^{1/2}\;w_3(\phi,X)\right)\;,
\end{equation}
where, to avoid confusion, we have explicitly stated the variable kept constant upon partial differentiation. This is to stress, for instance, that keeping $\bar{X}$ constant still leaves $X=X(\phi,\bar{X})\vert_{\bar{X}}$ variable by virtue of its dependence on $\phi$, which was introduced by the conformal and disformal factors (cf.  Eqn.~\eqref{eqn: Xbar}).

With these expressions, using Eqns.~\eqref{eqn: transf ddphi}, and~\eqref{eqn: transf F Fdual}, integrating by parts, we can write the result of the transformation as 
\begin{equation}
\int \text{d}^4x\sqrt{-\bar{g}}\;L_2(\bar{g})= \int \text{d}^4x\sqrt{-{g}}\;\left(L_2(g)+L_{d\;2}+p_{1}+p_{0}\right)\;,
\end{equation}

where $L_2(g)$ takes the same form as the initial Lagrangian, but valued in terms of the unbarred metric.  $L_{d\;2}$ contains all the terms quadratic in the second derivatives of the scalar, which do not take the same form as $L_2$, while $p_{1}$ and $p_{0}$ are of first and zeroth order in the second derivatives of the scalar. 

First, at order $\mathcal{O}(\nabla^2\phi)$,
\begin{align}
    L_{d\;2}&=w_4(\phi,X) \bigl(\tilde{F}^{\alpha \delta } \tilde{F}^{\gamma \zeta }{}_{;\delta}\; \phi_{;\alpha} \phi^{;\beta} \phi_{;\gamma}  \phi_{;\zeta\beta} + \tilde{F}^{\alpha \beta } \tilde{F}^{\gamma \delta } \phi_{;\delta\beta} (X \phi_{;\gamma\alpha} + \phi_{;\alpha} \phi_{;\zeta\gamma} \phi^{;\zeta})\bigr)\nonumber\\ &+w_5(\phi,X)\;\tilde{F}^{\alpha \beta } \tilde{F}^{\gamma \delta } \; \Bigl(2 X^2 \phi_{;\gamma\alpha} \phi_{;\delta\beta} + \phi_{;\alpha} \phi_{;\zeta} \bigl(4 X \phi_{;\gamma}^{;\zeta} \phi_{;\delta\beta} + \phi_{;\gamma} (- \phi^{;\zeta}_{;\beta} \phi_{;\nu\delta} + \phi_{;\delta\beta} \phi_{;\nu}{}^{;\zeta}) \phi^{;\nu} \bigr)\Bigr)\;,
\end{align}
where $w_4$ and $w_5$ are not independent functions. They are defined in terms of the conformal/ disformal factors as,
\begin{equation}
\begin{array}{cc}
    w_4=-\frac{w_3\;D_{,X}}{C}\;,~~~~~~~~~~~~ &  w_5=\frac{D_{,X}\;\left(\frac{X\;w_3\;D_{,X}}{C}-w_{3,X}\right)}{K}\;.\label{eqn w4 and w5}
\end{array}
\end{equation}
Where $w_3\ne0$, the identity $w_3-2X^2 w_4=w_3K/C$ allows us to
eliminate $D_{,X}/C$ and write
\begin{equation}
    w_5=\frac{w_4\;(X\;w_4+w_{3,X})}{w_3-2X^2\;w_{4}}\,. \label{eqn:relation w4w5}
\end{equation}
Now, the terms generated by the conformal/ disformal transformation of $L_2$  at order $\mathcal{O}((\nabla^2\phi)^1)$ take the form, 
\begin{align}
     p_{1}&=\hat{w}_1(\phi,X)\; \tilde{F}^{\mu}{}_{\rho}\tilde{F}^{\nu\rho}\;\phi_{;\mu\nu}\nonumber\\
     &+\hat{w}_2(\phi,X)\;\tilde{F}^{\mu\rho}\tilde{F}^{\nu\sigma}\;\phi_{;\rho}\;\phi_{;\sigma}\;\phi_{;\mu\nu}\nonumber\\
     &+\hat{w}_0\; \tilde{F}^{\alpha \zeta } \tilde{F}_{\zeta \beta}  \phi_{;\alpha} \phi^{;\gamma} (2\;X \phi^{;\beta}_{;\gamma} + \tfrac{1}{2} \phi^{;\beta} \phi_{;\delta\gamma} \phi^{;\delta})\;,\label{eqn: p1 from L2}
\end{align}
where in the first two lines in Eqn.~\eqref{eqn: p1 from L2}, we recognize the tensor structures of the Lagrangian $L_1$. Thus, these first two lines of $p_1$ will contribute below to the definition of the remaining unbarred scalar functions $w_1$ and $w_2$, as follows
\begin{align}
    \hat{w}_1(\phi,X)&=-\frac{C_{,\phi}}{C^{1/2}\;\;j\;^{5/2}}\; \Bigg(  \bar{w}_3\, \;j\;  + 2\; X\; \bar{w}_{3,\bar{X}} \Bigg)\;,\\
    \hat{w}_2(\phi,X)&=\frac{1}{C^{3/2}\;\;j\;^{5/2}}\; \Bigg( \bar{w}_3\, \;j\; \bigl(-2 D\, C_{,\phi} + C\, D_{,\phi}\bigr) - \bar{w}_{3,\bar{X}}\;2\;C\;(C_{,\phi}-X\;D_{,\phi}) \Bigg)\;.
\end{align}
The third line of Eq.~\eqref{eqn: p1 from L2} gives a new operator
linear in $\phi_{;\mu\nu}$. Its coefficient is fixed by the disformal
transformation. The degree count follows from invertibility of the map
for the complete action. The contribution to $w_0$ from $L_2$ is
\begin{equation}
    \hat{w}_0=-\frac{C_{,\phi}\;D_{,X}}{C^{3/2}\;\;j\;^{5/2}}\; \Bigg(   \bar{w}_3\, \;j + 2 X \bar{w}_{3,\bar{X}} \Bigg)\;.
\end{equation}

Finally, the terms generated by the conformal/ disformal transformation of $L_2$  at zeroth  order in the second derivatives of the field, $\mathcal{O}((\nabla^2\phi)^0)$, take the form,

\begin{align}
     p_{0}= &-\frac{1}{4}\hat{g}_0(\phi,X)\; F_{\mu\nu}F^{\mu\nu}\nonumber\\
     &+\hat{g}_2(\phi,X)\;F^{\mu}{}_{\rho}F^{\nu\rho}\phi_{;\mu}\phi_{;\nu}\;,
\end{align}
where

\begin{dmath}
    \hat{g}_0(\phi,X) =\frac{4\;X}{C^{5/2}\;\;j\;^{5/2}}\;  \Big( \bar{w}_3\;j\;\left((-C+X\;D)\;C_{,\phi}^2+j\;C\;C_{,\phi\phi}+X\;C\;C_{,\phi}D_{,\phi}\right)-\bar{w}_{3,\bar{X}}\;X\;C\;C_{,\phi}\;j_{,\phi}\Big)\,,
\end{dmath}

\begin{dmath}
    \hat{g}_2(\phi,X) =\frac{1}{2\;C^{5/2}\;\;j\;^{5/2}}\; \Big(-\bar{w}_{3} \; j\;\left(C_{,\phi}^2\;(-3\;C+2\;X\;D)+2\;j\;C\;C_{,\phi\phi}+2\;X\;C\;C_{,\phi}\;D_{,\phi}\right)+\bar{w}_{3,\bar{X}}\;4\;X\;C\;C_{,\phi}\;(C_{,\phi}-X\;D_{,\phi})\Big)\,.
\end{dmath}

    As a cross-check, note that the contribution of the transformed $L_2$ to  Lagrangians with lower powers of second derivatives of the field, $p_1$ and $p_0$, vanish if $C$ is constant and $D=D(X)$.

\subsubsection{Transformation of $L_1$}

Taking the conformal/ disformal transformation on the $\mathcal{O}((\nabla^2\phi)^1)$ $L_1$ Lagrangian, we obtain
\begin{equation}
\int \text{d}^4x\sqrt{-\bar{g}}\;L_1(\bar{g})=\int \text{d}^4x\sqrt{-{g}}\;\left( q_1+q_{0}\right)\;,
\end{equation}
where $q_1$ contains all the terms linear in the second derivatives of the scalar,  while $q_{0}$ is of zeroth order in the second derivatives of the scalar. In particular, $q_1$ contains terms with the same structure as $L_1$, $\hat{\hat{w}}_1$ and $\hat{\hat{w}}_2$, as well as the new type terms we had encountered in the last section $\hat{\hat{w}}_0$:

\begin{align}
    q_1&=\hat{\hat{w}}_1(\phi,X)\; \tilde{F}^{\mu}{}_{\rho}\tilde{F}^{\nu\rho}\;\phi_{;\mu\nu}\nonumber\\
     &+\hat{\hat{w}}_2(\phi,X)\;\tilde{F}^{\mu\rho}\tilde{F}^{\nu\sigma}\;\phi_{;\rho}\;\phi_{;\sigma}\;\phi_{;\mu\nu}\nonumber\\
     &+\hat{\hat{w}}_0\; \tilde{F}^{\alpha \zeta } \tilde{F}_{\zeta \beta}  \phi_{;\alpha} \phi^{;\gamma} (2\;X \phi^{;\beta}_{;\gamma} + \tfrac{1}{2} \phi^{;\beta} \phi_{;\delta\gamma} \phi^{;\delta})\;,\label{eqn: q1 from L1}
\end{align}
where
\begin{align}
    \hat{\hat{w}}_1(\phi,X)&=\frac{C^{1/2}\, \bar{w}_1}{\;\;j\;^{3/2}}\;,\label{eqn hhw1}\\
    \hat{\hat{w}}_2(\phi,X)&=\frac{1 }{C^{1/2}\;\;j\;^{3/2}}\; \Big( D\, \bar{w}_1 + \bar{w}_2 \Big)\,,\\
    \hat{\hat{w}}_0(\phi,X)&=\frac{D_{,X}\;\bar{w}_1}{C^{1/2}\;\;j\;^{3/2}}\;.\label{eqn hhw0} 
\end{align}
On the other hand, at zeroth  order in the second derivatives of the field, $\mathcal{O}((\nabla^2\phi)^0)$,
\begin{align}
    q_{0}= &-\frac{1}{4}\hat{\hat{g}}_0(\phi,X)\; F_{\mu\nu}F^{\mu\nu}\nonumber\\
    &+\hat{\hat{g}}_2(\phi,X)\;F^{\mu}{}_{\rho}F^{\nu\rho}\phi_{;\mu}\phi_{;\nu}\;,
\end{align}
where,
\begin{dmath}
    \hat{\hat{g}}_0(\phi,X) =\frac{4\;X^2}{C^{3/2}\;\;j\;^{3/2}}\; \Bigg( \bar{w}_2\, C_{,\phi} + \bar{w}_1\, \bigl(D\, C_{,\phi} -  C\, D_{,\phi}\bigr) \Bigg)\,,
\end{dmath}
\begin{dmath}
    \hat{\hat{g}}_2(\phi,X) =\frac{1}{\;C^{3/2}\;\;j\;^{3/2}}\; \Bigg( -  \bar{w}_2\, X \; C_{,\phi}  +  \bar{w}_1\, \; \Bigl(- \bigl(C\, + D\, X\bigr) C_{,\phi} + C\, X D_{,\phi}\Bigr) \Bigg)\,.
    \end{dmath}

Once again, notice that the contribution of the transformed $L_1$ to  the Lagrangian with lower powers of second derivatives of the field, $q_0$, vanishes if $C$ is constant and $D=D(X)$.

\subsubsection{Transformation of $L_0$}

Finally, the transformation of the low derivative Lagrangian $L_0$ is of course closed. Nevertheless, it is worth noting that the $\bar{g}_0$ part of the Lagrangian ---the conformal scalar--vector coupling $F_{\mu\nu}F^{\mu\nu}$--- written in terms of $\bar{g}_{\mu\nu}$ produces a term proportional to $F^{\mu}{}_{\rho}F^{\nu\rho}\phi_{;\mu}\phi_{;\nu}$, when written in terms of the unbarred metric $g_{\mu\nu}$.
\begin{equation}
\int \text{d}^4x\sqrt{-\bar{g}}\;L_0(\bar{g})=\int \text{d}^4x\sqrt{-{g}}\;k_{0}(g)\;,
\end{equation}
where
\begin{align}
    k_{0}= &-\frac{1}{4}\hat{\hat{\hat{g}}}_0(\phi,X)\; F_{\mu\nu}F^{\mu\nu}+\hat{\hat{\hat{g}}}_2(\phi,X)\;F^{\mu}{}_{\rho}F^{\nu\rho}\phi_{;\mu}\phi_{;\nu}\;,\label{eqn new L0 from L0}
\end{align}
and,
\begin{dmath}
    \hat{\hat{\hat{g}}}_0(\phi,X) =\frac{j^{1/2}\;\bar{g}_0}{C^{1/2}}\;, \label{eqn new g0 from L0}
\end{dmath}
\begin{dmath}
    \hat{\hat{\hat{g}}}_2(\phi,X) =\frac{1}{2\;C^{1/2}\;\;j\;^{3/2}}\; \Bigg(2 C\, \bar{g}_2\,  + \, D\, \bar{g}_0 \;j \Bigg)\,. \label{eqn new g2 from L0}
    \end{dmath}

    \subsubsection{Beyond SVT lagrangian}

   All in all, with the transformations of the $L_i$ pieces of the SVT Lagrangian, we can finally write the Beyond SVT Lagrangian, gathering all contributions as $ L_{\text{bSVT}}= L_{\text{SVT}}+L_{d\;1}+L_{d\;2}$ with $L_{\text{SVT}}$ written as in  Eqns.~\eqref{eqn:g0Lagrangian}-\eqref{eqn:w3Lagrangian} and as in  and Eqns.~\eqref{eqn:d1 Lagrangian}-\eqref{eqn:d2 Lagrangian} with
    \begin{align}
    w_i(\phi,X)&=\hat{w}_i+ \hat{\hat{w}}_i\;,\\
    g_j(\phi,X)&=\hat{g}_j+ \hat{\hat{g}}_j+ \hat{\hat{\hat{g}}}_j\;,
\end{align}
    where the hatted functions, with $i=0,1,2$ and $j=0,2$, were computed in the previous sections. For completeness, let us give the final relations between initial and final Lagrangian functions,
\begin{dmath}
    g_0(\phi,X) =\frac{1}{C^{5/2}\;\;j\;^{5/2}}\; \Bigg(C^2\,\bar{g}_0\,j^3
+4\,\bar{w}_{3}\,j\,X\Big(D\,X\,C_{,\phi}^2 - C\big(C_{,\phi}^2 + 2\,D\,X\,C_{,\phi\phi} - X\,C_{,\phi}\,D_{,\phi}\big) + C^2\,C_{,\phi\phi}\Big)
+4\,\bar{w}_{3,\bar{X}}\,C\,X^2\,C_{,\phi}\big(2\,X\,D_{,\phi} - C_{,\phi}\big)
+4\,C\,\bar{w}_2\,j\,X^2\,C_{,\phi}
-4\,C\,\bar{w}_1\,j\,X^2\big(C\,D_{,\phi} - D\,C_{,\phi}\big)\Bigg)\,,
\end{dmath}
\begin{dmath}
    g_2(\phi,X) =\frac{1}{2\;C^{5/2}\;\;j\;^{5/2}}\; \Bigg(2\,C^3\,\bar{g}_2\,j + C^2\,D\,\bar{g}_0\,j^2
- \bar{w}_{3}\,j\Big(2\,D\,X\,C_{,\phi}^2 + 2\,C^2\,C_{,\phi\phi} - C\big(3\,C_{,\phi}^2 + 4\,D\,X\,C_{,\phi\phi} - 2\,X\,C_{,\phi}\,D_{,\phi}\big)\Big)
+ 4\,\bar{w}_{3,\bar{X}}\,C\,X\,C_{,\phi}\big(C_{,\phi} - X\,D_{,\phi}\big)
- 2\,C\,\bar{w}_2\,j\,X\,C_{,\phi}
+ 2\,C\,\bar{w}_1\,j\Big(C\,X\,D_{,\phi} - (C + D\,X)C_{,\phi}\Big)\Bigg)\,,
    \end{dmath}
    \begin{dmath}
       w_0(\phi,X)=\frac{D_{,X}}{C^{3/2}\;j^{5/2}} \Big(C\,j\,\bar{w}_1 - j\,\bar{w}_3\,C_{,\phi} - 2\,X\,\bar{w}_{3,\bar{X}}\,C_{,\phi}\Big)
    \end{dmath}
\begin{dmath}
    w_1(\phi,X) =\frac{1}{C^{1/2}\;\;j\;^{5/2}}\; \Bigg(C\, \bar{w}_1\, \;j\; -  \bar{w}_3\, \;j\; C_{,\phi} - 2 X \bar{w}_{3,\bar{X}} C_{,\phi}\Bigg)\,,
    \end{dmath}
    \begin{dmath}
    w_2(\phi,X) =\frac{1}{C^{3/2}\;\;j\;^{5/2}}\; \Bigg(\bar{w}_{3}\,j\Big(C\,D_{,\phi} - 2\,D\,C_{,\phi}\Big)
- 2\,\bar{w}_{3,\bar{X}}\,C\big(C_{,\phi} - X\,D_{,\phi}\big)
+ C\,\bar{w}_1\,D\,j
+ C\,\bar{w}_2\,j\Bigg)\,,
    \end{dmath}
\begin{dmath}
    w_3(\phi,X) =\frac{\bar{w}_3}{C^{1/2}\;\;j\;^{1/2}}\;.
\end{dmath}
    
For fixed unbarred seed coefficients, Eq.~\eqref{eqn:relation w0w4w5}
expresses $w_0,w_4,w_5$ in terms of one additional function
$r(\phi,X)=D_{,X}/C$. On a patch where $w_3\ne0$ one may equivalently
use $w_4$ as this function.

\section{Cosmological perturbations in Beyond SVT theories}\label{sec FLRW bSVT}

\subsection{Adding a Scalar--Tensor sector}

In this section we analyze the speed of perturbations on a spatially flat FLRW background. Due to the high symmetry of the background, the new $L_{bSVT}$ Lagrangians will not contribute to the equations for the background fields. To have a scalar mode at all, we must add a scalar-tensor (ST) sector. As it is well known, Beyond Horndeski theory (BH) is stable against conformal/ disformal transformations of the metric of the form Eqn.~\eqref{eqn:disformalTildeMetric}. Namely, when the conformal factor depends only on $\phi$, while the disformal factor is a general function of both $\phi$ and $X$. $L_{bSVT}$ shares this property. Thus, it would be natural to add BH as the ST sector to $L_{bSVT}$. However, adding up two degenerate theories will not yield in general a degenerate, free of ghosts theory. 

For the higher-derivative SVT couplings we take the tensor and vector
sectors from a single regular transformation of the action

\begin{align}
    L=L_H+L_{SVT}\;,\label{eqn LHSVT}
\end{align}
such that degeneracy conditions are guaranteed by the invertibility of the field transformation in Eqn.~\eqref{eqn:disformalTildeMetric}. The broader class of theories $L_{BH}+L_{bSVT}$ which are not related by a transformation of the metric~\eqref{eqn:disformalTildeMetric} to the low derivative theory~\eqref{eqn LHSVT}, require  conditions for the degeneracy of the kinetic matrix---a task that we postpone for a future study.

With this restriction, all the ST sectors to be considered below take the form of a quadratic BH Lagrangian  written as   \cite{Kobayashi:2019hrl,Gleyzes:2014dya,Gleyzes:2014qga},
\begin{align}
    &L_{BH}=L_H+{L}_{F4}
\end{align}
where ${L}_H$ is the Lagrangian of Horndeski theory, the most general leading to second order equations of motion, although here restricted to $G_5=G_5(\phi)$
\begin{align}
			&{L}_H={L}_2 + {L}_3 + {L}_4 + {L}_5,\\
			&{L}_2=G_2(\phi,X), \\
			&{L}_3=-G_3(\phi,X)\Box\phi,\\
			&{L}_4={{G_4(\phi,X)R}}+G_{4X}(\phi,X)\left[\left(\Box\phi\right)^2-\nabla_\mu\nabla_\nu\phi\,\nabla^\mu\nabla^\nu\phi\right],\\
            &{L}_5=G_5(\phi)G^{\mu\nu}\,\nabla_\mu\nabla_\nu\phi 
		\end{align}
        and, 
\begin{align}
            &{L}_{F4}=F_4(\phi,X)\epsilon^{\mu\nu\rho}{}_{\sigma}\,\epsilon^{\mu'\nu'\rho'\sigma}\,\nabla_\mu\phi\,\nabla_{\mu'}\phi\,\Big(\nabla_\nu\nabla_{\nu'}\phi\Big)\,\nabla_\rho\,\nabla_{\rho'}\phi\,,
        \end{align}
        where we assume that $F_4$ is not a free function, but rather, it is given in terms of $G_4,\;C$ and $D$,
        \begin{align}
    F_4(\phi,X)&=\frac{D_{,X}\;(G_4-2\;X\;G_{4,X})}{2\;(C+2\;X^2\;D_{,X})}\;,
\end{align}
as we are assuming it is obtained by the field transformation~\eqref{eqn:disformalTildeMetric} in the theory~\eqref{eqn LHSVT}. 
        
In our case, we are mostly interested in the case where $G_{5,X}=F_5=0$, because---as far as it is   currently known---only under such assumptions it is possible to have tensor and vector modes that propagate at exactly the same speed \cite{Mironov:2024idn,Mironov:2024wbx}. Furthermore, we can fully study the case including $G_5(\phi)$ by analyzing only the quadratic theory with up to $L_4,\;L_{F_{4}}$. To that end, we can use the following identity\footnote{A particular case of such identity is, for instance, identified in \cite{Kobayashi:2011nu}. It can be checked with the identity $R^{\mu\nu}\phi_{;\mu}\phi_{;\nu}=\phi^{;\nu}(\nabla_\mu\nabla_\nu\nabla^\mu\phi-\nabla_\nu\Box\phi)$} in Horndeski theory:  
\begin{align}
    \int\text{d}^Dx\;\sqrt{-g}\;G_5(\phi)\;G^{\mu\nu}\phi_{;\mu\nu}=\int\text{d}^Dx\;\sqrt{-g}(L_4+L_3+L_2)+\text{ boundary terms}\;,\label{eqn:idHorndeski50}
\end{align}
with
\begin{equation}
    \begin{array}{ccc}
        G_2=-2\;X^2\;G_{5,\phi\phi\phi}\;, & G_3=-3\;X\;G_{5,\phi\phi}\;, & G_4=-\;X\;G_{5,\phi}\;.\label{eqn:idHorndeski5}
    \end{array}
\end{equation}

\subsection{Speeds of tensor and vector modes on the FLRW background}

Let us consider the perturbed metric and $U(1)$ gauge vector written as,
\begin{eqnarray}
    ds^2&=&(g_{\mu\nu}+ \delta h_{\mu\nu})\text{d}x^{\mu}\text{d}x^{\nu}\,,\label{eqn:perturbed metric}\\
    A^{\mu}&=&A^{(0)\,\mu}+ \delta A^{\mu}\,, \label{eqn:perturbed 4vector}
\end{eqnarray}
while the scalar $\phi(x^{\mu})$ is expanded as $\phi(t)+\delta \pi(x^{\mu})$. The background, spatially flat FLRW metric is written as usual
\begin{align}
    ds^2=g_{\mu\nu}\text{d}x^{\mu}\text{d}x^{\nu} =- dt^2 + a(t)^2 \left(dx^2 + dy^2 + dz^2\right)\,,
\end{align}
where $a(t)$ is the scale factor. Spatial isotropy requires $F_{\mu\nu}^{(0)}=0$. We choose a gauge in which $A_\mu^{(0)}=0$.

We take the usual decomposition of perturbations for $ \delta h_{\mu \nu},\, \delta A^{\mu}$ into irreducible components under spatial rotations:
\begin{subequations}
\begin{align}
&\delta h_{00}=2\Phi \\
&\delta h_{0 i}=-\partial_{i} \beta + Z_i, \\
&\delta h_{i j}=-2\Psi \delta_{i j}-2 \partial_{i}\partial_{j} E - \left(\partial_{i}W_j+\partial_{j}W_i\right)+h_{i j},\\
&\delta A_{0}=\gamma,\\
&\delta A_{i}=\partial_{i}\alpha + A_{i},\\
&\delta\pi=\chi, 
\end{align}    \label{eqn decomposition}
\end{subequations}
where $\Phi, \beta, \Psi, E, \chi, \varphi, \alpha, \gamma$ are scalar fields, $Z_{i}, W_{i}, A_{i}$ are transverse two-component vector fields and $h_{ij}$ is the transverse traceless two-component tensor. For the purposes of this work we will ignore the scalar perturbations.

At quadratic order in vector perturbations in the Lagrangian $L_{bSVT}$, we obtain, as usual,
\begin{flalign}
  S^{(2)}_{vector} = \int &\mathrm{d}t\,\mathrm{d}^3x\,a\,   \left[ {G}_{A}\: \left(\dot{{A}_i}\right)^2- \frac{1}{a^2} {F}_{A}\, \left( \partial_i{A}_j\right)^2  \right]\,,\label{eqn vector sectorHSVT}
\end{flalign}
because the vector perturbations of metric are nondynamical and do not couple to the vector perturbation of the $U(1)-$gauge vector. The speed of the vector modes in $L_{bSVT}$ takes the form $c_{A-bSVT}^2=c_A^2=\frac{F_A}{G_A}$,
\begin{align}
    c_{A-bSVT}^2=\frac{g_0+4\;H^2\;w_3+4\;\dot{H}\;w_3-2\;\ddot{\phi}\;(w_1+2\;X^2\;w_0)+H\;(4\;\dot{\phi}\;\ddot{\phi}\;w_{3,X}-2\;\dot{\phi}\;(w_1-2\;w_2\;X))}{g_0+4\;g_2\;X-4\;H\;\dot{\phi}\;w_1+4\;H^2\;(w_3+2\;X\;(w_{3,X}+X\;(w_4+2\;w_5\;X)))}\;.\label{eqn speed cA}
\end{align}
Let us recall that $w_0,\;w_4,$ and $w_5$---the contributions in $L_{bSVT}$ generated by the field transformation in $L_{SVT}$--- are not free functions, but rather, they are given in terms of $w_1,\;w_3$ and the factors $C,\;D$ of the field redefinition. It is convenient to express the speed of the vector modes in terms of the latter only. Recalling that $K(\phi,X)=C+2\;X^2\;D_{,X}$, using Eqns.~\eqref{eqn:relation w0w4w5} and~\eqref{eqn w4 and w5}
\begin{align}
    c_{A-bSVT}^2=\frac{C\;K\;\Big(g_0+4\;H^2\;w_3+4\;\dot{H}\;w_3+H\;(4\;\dot{\phi}\;\ddot{\phi}\;w_{3,X}-2\;\dot{\phi}\;(w_1-2\;w_2\;X))\Big)-2\;\ddot{\phi}\;K^2\;w_1}{C\;K\;\Big(g_0+4\;g_2\;X-4\;H\;\dot{\phi}\;w_1\Big)+4\;H^2\;C^2\;(w_3+2\;X\;w_{3,X})}\;,\label{eqn speed cA CD}
\end{align}
where $K=C$ if $D_{,X}=0$. In this case the expression for $c_A^2$
reduces to its SVT form in terms of the unbarred coefficients.
To compare the speeds in the two frames, note that
$d\bar t=\sqrt j\,dt$ and $\bar a=\sqrt C\,a$. Hence, with the speed of gravitational waves in the cosmological medium, $c_g$),
\begin{equation}
 c_g^2=\frac{j}{C}\,\bar c_g^2,\qquad
 c_A^2=\frac{j}{C}\,\bar c_A^2 .
 \label{eqn speed }
\end{equation}
Equality of the two speeds can therefore be tested in the Horndeski--SVT
seed frame. In the following argument all quantities refer to that frame
and we suppress the bars:  Require $c_g^2=c_A^2$ as an identity on regular spatially flat FLRW
backgrounds with $X>0$. The numerator of $c_A^2$ in
Eq.~\eqref{eqn speed cA} contains $4w_3\dot H$, whereas the Horndeski
tensor speed is independent of $\dot H$. Thus $w_3=0$ throughout the
domain under consideration. To see the remaining restriction note that
\begin{align}
 c_g^2&=\frac{T_0- XG_{5,X} \ddot\phi}{T_1-XG_{5,X} (H\dot\phi)},&
 c_A^2&=\frac{g_0-2w_1 \ddot\phi-2H\dot\phi(w_1-2Xw_2)}{M-4 H\dot\phi w_1},
\end{align}
where $T_0=G_4-XG_{5,\phi}$, $T_1=G_4-2XG_{4,X}+XG_{5,\phi}$,
and $M=g_0+4Xg_2$.
The tensor expression follows from the Horndeski quadratic action
\cite{Kobayashi:2019hrl}. Cross-multiplication and comparison of the
coefficients of $H\dot\phi \ddot\phi$ and $\ddot\phi$ give $2 XG_{5,X} w_1=0$ and $ XG_{5,X} M=2T_1w_1$,
respectively. If $ G_{5,X}\ne0$, both $w_1$ and $M$ vanish, and the vector
kinetic coefficient vanishes identically. Thus regular propagation on
arbitrary FLRW backgrounds  requires $G_{5,X}=0$.

For the general higher-derivative vector sector, the preceding argument
uses a common disformal transformation of the complete seed Lagrangian. We now
specialize the photon action to the two first-derivative couplings
$g_0$ and $g_2$. These couplings contain no derivatives of the metric
and no second derivatives of $\phi$. In the following we allow the
quartic beyond-Horndeski function $F_4$ to be independent.  As is well known, in this
case the photon and tensor speeds can coincide
\cite{Mironov:2024idn,Mironov:2024wbx,Babichev:2024kfo}. The tensor
quadratic action is

\begin{align}
    S_{tensor}^{(2)}=\int \mathrm{d} t \mathrm{~d}^3 x\, a^3  \left[{G}_\tau \left(\dot{h}_{i j}\right) ^2-\frac{{F}_\tau}{a^2}\left( {\partial_k} h_{i j}\right)^2\right]\label{eqn:tensor_action}
\end{align}
where the speed of gravitational waves in the cosmological medium ($c_g$) is,
\begin{align}
c_g^2=\frac{{F}_\tau}{{G}_\tau}=\frac{ G_4 }{ G_4 -2\;X\; G_{4X}-4\;X^2\;F_4 }\,.\label{eqn cg}
\end{align}
If $g_0=G_4$ and $g_2=-\frac{1}{2}\;\big(G_{4,X}+2\;X\;F_4\big)$, and there is not other contribution to the SVT Lagrangian, then $c_A=c_g$.

\section{Conformally/ disformally transforming to the Kaluza-Klein reductions of 5D Scalar--Tensor theories}\label{sec:general SVT and KK}

As a particular case of the study of disformal transformations of SVT theories, it is interesting to analyze an SVT sector of the Kaluza--Klein (KK) compactifications of certain five dimensional (D) Scalar--Tensor theories  \cite{Mironov:2024idn,Mironov:2024umy,Mironov:2024wbx}. These KK reductions are SVT theories containing the 4D metric, a $U(1)$ gauge invariant vector and two scalars, one of them the dilaton. In particular, if one freezes the dilaton, a subclass becomes evidently interesting, as the tensor and vector modes propagate at the same speed on a cosmological background, while the scalar sector coincides with that of very well studied ST theories---at least at first order in a perturbative expansion. In this section, we wish to study how this interesting subclass is related to other SVTs under conformal/ disformal transformations of the type \eqref{eqn:disformalTildeMetric}.

In particular, we will consider the KK reductions of Horndeski and Beyond Horndeski (BH) theories shown in \cite{Mironov:2024idn,Mironov:2024wbx}.         In fact, it was already shown in Ref.~\cite{Babichev:2024kfo} that generally, Beyond Horndeski (BH) theories with an extra Scalar--Vector sector, and with the property $c_g=c_A\neq 1$ are related to BH theories with $c_g=c_A= 1$ by means of a conformal/ disformal transformation of the type \eqref{eqn:disformalTildeMetric}. We follow below a different approach than that employed in Ref.~\cite{Babichev:2024kfo} to spell out the direct relation between the KK reductions  to BH theories. These discussions will help to reveal interesting identities that were not directly discussed in  Ref.~\cite{Babichev:2024kfo}. It will also serve to uncover new cases in the next section.

As we will be focused on the tensor and vector sectors, the transformation of the scalar functions  $G_4,\; \;F_4$ and $G_5(\phi)$ under conformal/ disformal transformations are specially useful. In particular, by the constraint $c_g=c_A\neq 1$ we are assuming vanishing $F_5$ and $G_{5,X}$ (cf. \cite{Mironov:2024idn,Mironov:2024wbx}). Furthermore, as we showed in Eqns.~\eqref{eqn:idHorndeski50},~\eqref{eqn:idHorndeski5}, with the transformation of an initial function $\bar{G}_4$ we can immediately generate the transformation of $\bar{G}_5(\phi)$. Thus,  specially relevant to our discussion is the transformation of the scalar functions $\bar{G}_4(\phi,\bar{X})$ and $\bar{F_4}(\phi,\bar{X})$ \cite{BenAchour:2016cay},
\begin{align}
    G_4(\phi,X)&=\sqrt{C\;(C-2\;D\;X)}\;\bar{G}_{4}(\phi,\;\bar{X})\;,\label{eqn transf G4}\\
    F_4(\phi,X)&=\frac{C^{\frac{3}{2}}\bar{F}_4(\phi,\bar{X})}{(C-2\;X\;D)^{\frac{5}{2}}}+\frac{D_{,X}\;(G_4-2\;X\;G_{4,X})}{2\;(C+2\;X^2\;D_{,X})}\;.\label{eqn transf F4}
\end{align}
For this section only low derivative SVT's will be necessary, thus let us recall the  conformal/ disformal transformation of the $L_{\bar{g}_0}$ and $L_{\bar{g}_2}$ pieces of the Lagrangian,
\begin{align}
    L_{0}&= -\frac{1}{4}\bar{g}_0\;\bar{F}_{\mu\nu}\bar{F}^{\mu\nu}+\bar{g}_2\;\bar{F}^{\mu}{}_{\rho}\bar{F}^{\nu\rho}\phi_{;\mu}\phi_{;\nu}\;.\label{eqn seed dAdphi lagrangian}
\end{align}
As we showed in Eqn.~\eqref{eqn new L0 from L0}, the conformal/ disformal transformation of $L_0$ is closed, in the sense that it produces another $L_0$ Lagrangian with the following functions
\begin{equation}
\begin{array}{cc}
    g_0(\phi,X) =\frac{j^{1/2}\;\bar{g}_0}{C^{1/2}}\;,~~~~~~ &  g_2(\phi,X) =\frac{1}{2\;C^{1/2}\;\;j\;^{3/2}}\; \Bigg(2 C\, \bar{g}_2\,  + \, D\, \bar{g}_0 \;j \Bigg)\,. 
\end{array}\label{eqn reminder transf g0 g2}
\end{equation}

\subsection{KK compactifications of Horndeski theory}

Let us start with the KK compactification of 5D Horndeski theory with a frozen dilaton. The resulting Lagrangian in 4D takes the form \cite{Mironov:2024idn,Mironov:2024umy}

\begin{align}
    L&=L_H(G_2,\;G_3,\;G_4,\;G_5(\phi))+L_{4A}+L_{5A}\;\label{eqn luminal H}\\
    L_{4A}&=-\frac{1}{4}\;G_4\;F_{\mu\nu}F^{\mu\nu}-\frac{1}{2}\;G_{4,X}\;F_{\mu\sigma}F_{\nu}{}^\sigma\;\phi^{;\mu}\;\phi^{;\nu}\\
    L_{5A}&=G_5(\phi)\;\left(\frac{1}{8}\;F^{\mu\nu}F_{\mu}{}^\rho\;(-4\;\phi_{;\rho\nu}+g_{\rho\nu}\Box\phi)+\frac{1}{2}F_{\mu\nu}\nabla_\sigma F^{\nu\sigma}\phi^{;\mu}\right)\label{eqn L5A}
\end{align}
where we have chosen the particular case where $L_H(G_2,\;G_3,\;G_4,\;G_5(\phi))$ is the Horndeski Lagrangian with  $G_5$ only depending on $\phi$, and the other $G_2,\;G_3,\;G_4$ are general functions of both $\phi$ and $X$. As discussed above, an interesting property of the theory in Eqn.~\eqref{eqn luminal H} is that the speeds of the tensor $(c_g)$, and the vector modes $(c_A)$ coincide on a FLRW background, even if $G_4$ depends on $X$ and $G_5$ is nonzero.

  Now, we set to find a  BH Lagrangian with a Scalar--Vector sector, such that $c_g=c_A=1$ and which, upon a conformal/ disformal transformation of the form \eqref{eqn:disformalTildeMetric}, reproduces the Lagrangian~\eqref{eqn luminal H}. 

  \subsubsection{Relation between quadratic theories}
  
  Let us first consider the conformal/ disformal transformation of a {\it quadratic} BH theory with $\bar{G}_5=\bar{F}_5=0$, and with the property $\bar{c}_g=\bar{c}_A=1$.

In the parity-even sector quadratic in $F_{\mu\nu}$ with scalar--vector
couplings restricted to $\bar g_0$ and $\bar g_2$, requiring
$\bar c_A=1$ for arbitrary timelike scalar gradients sets $\bar g_2=0$.
The remaining term is

\begin{align}
    L_{\bar{g}_0}=-\frac{1}{4}\;\bar{g}_0(\phi,\bar{X})\;F_{\mu\nu}F^{\mu\nu}\;.\label{eqn:conformal Maxwell}
\end{align}
Thus, our seed theory is
\begin{align}
    L=L_{BH}\left(\bar{G}_2,\;\bar{G}_3,\;\bar{G}_4,\;\bar{F}_4=-\frac{1}{2\;\bar{X}}\;\bar{G}_{4,\bar{X}},\;\bar{G}_5=\bar{F}_5=0\right)+L_{\bar{g}_0}\;,\label{eqn initial BHg0 lag}
\end{align}
where the condition
\begin{align}
    \bar{F}_4=-\frac{1}{2\;\bar{X}}\;\bar{G}_{4,\bar{X}} \label{eqn initial F4bar luminal}
\end{align}
is assumed, such that $\bar{c}_g=1$ also holds on a FLRW background\footnote{Let us highlight that we follow the same notation as before of using barred quantities to denote initial scalar functions and other objects valued on the initial barred-metric.}.

As we want to map the BH theory~\eqref{eqn initial BHg0 lag} to the KK compactification of Horndeski theory, we set the new function $F_4(\phi,X)$ to vanish. Namely, by Eqn.~\eqref{eqn transf F4},
\begin{align}
    F_4(\phi,X)&=\frac{C^{\frac{3}{2}}\bar{F}_4(\phi,\bar{X})}{(C-2\;X\;D)^{\frac{5}{2}}}+\frac{D_{,X}\;(G_4-2\;X\;G_{4,X})}{2\;(C+2\;X^2\;D_{,X})}=0\;.
\end{align}
Using Eqns.~\eqref{eqn initial F4bar luminal} and \eqref{eqn transf G4}, we obtain the disformal factor
\begin{align}
    D(\phi,X)=-\frac{C\;G_{4,X}}{G_4-2\;X\;G_{4,X}}\;.\label{eqn disformal to Horndeski}
\end{align}
Now, the SVT Lagrangian $ L_{\bar{g}_0}$ in Eqn.~\eqref{eqn initial BHg0 lag} transforms as given in Eqn.~\eqref{eqn reminder transf g0 g2}. Using the disformal factor in Eqn.~\eqref{eqn disformal to Horndeski} the new SVT Lagrangian takes the form 
\begin{align}
    L_{g_0}=\frac{\bar{g}_0(\phi,\bar{X})}{\sqrt{G_4\;(G_4-2\;X\;G_{4,X})}}\left(-\frac{1}{4}\;G_4\;F_{\mu\nu}F^{\mu\nu}-\frac{1}{2}\;G_{4,X}\;F_{\mu\sigma}F_{\nu}{}^\sigma\;\phi^{;\mu}\;\phi^{;\nu}\right)\;,
\end{align}
where we assumed $G_4>0$ and $G_4-2XG_{4,X}>0$. Let us note that it has produced a conformal and disformal coupling of the scalar to the vector (See that the rhs in the second Eqn.~\eqref{eqn reminder transf g0 g2} has a contribution from $\bar{g}_0$). 

All in all, if our initial conformal coupling of the vector to the scalar in the  Lagrangian Eqn.~\eqref{eqn initial BHg0 lag}  is $\bar{g}_0(\phi,\bar{X}(X))=\sqrt{G_4\;(G_4-2\;X\;G_{4,X})}$, then this conformal/ disformal transformation of Eqn.~\eqref{eqn initial BHg0 lag} reproduces the desired KK reduction Eqn.~\eqref{eqn luminal H} with frozen dilaton
\begin{align}
    L&=L_H(G_2,\;G_3,\;G_4,\;G_5=0)+L_{4A}\;,
\end{align}
where the specific form of the new scalar functions $G_2$ and $G_3$ with the disformal factor Eqn.~\eqref{eqn disformal to Horndeski} is not relevant to our discussion, as they do not affect the speed of the tensor modes (See their form in e.g. \cite{BenAchour:2016cay}).

\subsubsection{Relation including nonzero $G_5$}

Now, let us consider the case where $\bar{G}_5(\phi)$ is nonzero.  The first apparent issue is that,  according to Ref.~\cite{Babichev:2024kfo}, $L_{5A}$ should also be  related to $L_{\bar{g}_0}$ by a transformation of the metric \eqref{eqn:disformalTildeMetric}. Such relation seems in principle implausible, because $L_{5A}$ appears of order $\nabla\nabla\phi$ in the Lagrangian, Eqn.~\eqref{eqn L5A}, while $L_{\bar{g}_0}$ does not contain derivatives of the metric, and Eqn.~\eqref{eqn:disformalTildeMetric} depends on up to first derivatives of the scalar. Nevertheless, this relation can be shown to be correct, and in doing so, an interesting identity is revealed. 

To proceed we could take the same approach as before, considering the transformation of $\bar{G}_5$, in the seed Lagrangian
\begin{align}
    L=L_{BH}\left(\bar{G}_2,\;\bar{G}_3,\;\bar{G}_4,\;\bar{F}_4=-\frac{\bar{G}_{4,\bar{X}}-\bar{G}_{5,\phi}(\phi)}{2\;\bar{X}}\;,\;\bar{G}_5(\phi),\;\bar{F}_5=0\right)+L_{\bar{g}_0}\;,\label{eqn initial BHg0 2lag}
\end{align}
However, it is more instructive to use the identity in Eqns.~\eqref{eqn:idHorndeski50},~\eqref{eqn:idHorndeski5}. As this identity holds in 4D as well as in 5D, then the KK compactification of 5D $G_5(\phi)$ Lagrangian can be written as the KK compactification of $L_4+L_3+L_2$ Lagrangians with the particular functions in Eqn.~\eqref{eqn:idHorndeski5}. In particular, this implies that $L_{5A}$ can be written in the same form as $L_{4A}$. Indeed, by applying $G_4\to G_4-\;X\;G_{5,\phi}$ everywhere in the conformal/ disformal transformations of the last section, in the Lagrangian~\eqref{eqn initial BHg0 lag}, we immediately obtain the transformation of~\eqref{eqn initial BHg0 2lag}. All in all, the conformal/ disformal transformation of the seed theory ~\eqref{eqn initial BHg0 2lag} produces,
\begin{align}
    L&=L_H(G_2,\;G_3,\;G_4,\;G_5(\phi))+L_{4A}+L_{5A'}\;,
\end{align}
with 
\begin{align}
    L_{5A'}=\frac{1}{4}\;X\;G_{5,\phi}\;F_{\mu\nu}F^{\mu\nu}+\frac{1}{2}\;G_{5,\phi}\;F_{\mu\sigma}F_{\nu}{}^\sigma\;\phi^{;\mu}\;\phi^{;\nu}\;.\label{eqn KKH disf}
\end{align}
Thus, we find the rather surprising identity $L_{5A'}=L_{5A}$ up to boundary terms. Explicitly,
\begin{align}
   \int\sqrt{-g}\;& G_5(\phi)\;\left(\frac{1}{8}\;F^{\mu\nu}F_{\mu}{}^\rho\;(-4\;\phi_{;\rho\nu}+g_{\rho\nu}\Box\phi)+\frac{1}{2}F_{\mu\nu}\nabla_\sigma F^{\nu\sigma}\phi^{;\mu}\right)=\nonumber\\
    &\int\sqrt{-g}\left(\frac{1}{4}\;X\;G_{5,\phi}\;F_{\mu\nu}F^{\mu\nu}+\frac{1}{2}\;G_{5,\phi}\;F_{\mu\sigma}F_{\nu}{}^\sigma\;\phi^{;\mu}\;\phi^{;\nu}\right)+\text{ boundary terms}\;,\label{eqn:id5A}
\end{align}
which relates what appears to be a higher derivative Lagrangian (of order $\nabla\nabla\phi$) on the lhs to a lower derivative Lagrangian on the rhs. In fact, the identity Eqn.~\eqref{eqn:id5A} was previously reported in the general context of the classification of SVTs in Ref.~\cite{Gorji:2025lqr}.

\subsection{KK compactifications of Beyond Horndeski theory}

Similarly as in the previous section, we can reproduce the KK reduction of 5D Beyond Horndeski theory with $G_{5,X}=F_5=0$ and with a frozen dilaton ---such that $c_g=c_A\neq1$--- performing a conformal/ disformal transformation~\eqref{eqn:disformalTildeMetric} on  {\it a different} Beyond Horndeski theory with a conformally coupled vector with $\bar{c}_g=\bar{c}_A=1$.

The target theory in this section thus takes the form given in Ref.~\cite{Mironov:2024wbx}, 
\begin{align}
L&=L_{BH}\left(G_2,\;G_3,\;G_4,\;G_5(\phi),\;F_4,\;F_5=0\right)+L_{BH_{A}}\;\label{eqn luminal BH}\\
    L_{BH_{A}}&=-\frac{1}{4}\;(G_4-X\;G_{5,\phi})\;F_{\mu\nu}F^{\mu\nu}-\frac{1}{2}\;(G_{4,X}-G_{5,\phi}+2\;X\;F_4)\;F_{\mu\sigma}F_{\nu}{}^\sigma\;\phi^{;\mu}\;\phi^{;\nu}\;,\label{eqn target BHl}
\end{align}
where in $L_{BH_{A}}$ we have used the identity Eqn.~\eqref{eqn:id5A} to re-express $L_{5A}$ in a manifestly low derivative form. It is worth to remark that in Eqn.~\eqref{eqn luminal BH} $F_4$ and $G_4$ remain free, despite the fact that $c_g=c_A\neq1$ holds on FLRW.\bigskip

As seed theory we start once again with a BH  Lagrangian, but with fixed $\bar{F}_4$ as in  Eqn.~\eqref{eqn initial F4bar luminal}  and with conformally coupled vector, such that $\bar{c}_g=\bar{c}_A=1$,
\begin{align}
L=L_{BH}\left(\bar{G}_2,\;\bar{G}_3,\;\bar{G}_4,\;\bar{F}_4=-\frac{1}{2\;\bar{X}}\;(\bar{G}_{4,\bar{X}}-\bar{G}_{5,\phi}),\;\bar{G}_5(\phi),\;\bar{F}_5=0\right)+L_{\bar{g}_0}\;.\label{eqn initial BHg0 lag cubic}
\end{align}
Taking the conformal/ disformal transformation~\eqref{eqn:disformalTildeMetric} in the latter Lagrangian, and using once again Eqn.~\eqref{eqn transf G4} in Eqn.~\eqref{eqn transf F4}, but letting $F_4(\phi,X)$ be a free function ---as in the target theory~\eqref{eqn target BHl}--- we obtain the disformal factor
\begin{align}
    D(\phi,X)=-\frac{C\;(G_{4,X}-G_{5,\phi}+2\;X\;F_4)}{G_4+X\;G_{5,\phi}-2\;X (G_{4,X}+2\;X\;F_4)}\;.\label{eqn disformal to BHorndeski}
\end{align}
Substituted in  Eqn.~\eqref{eqn reminder transf g0 g2} for the particular function\begin{equation}\bar{g}_0(\phi,\;\bar{X})=\sqrt{(G_4-X\;G_{5,\phi})\;\left(G_4-\;X\;\left(2\;G_{4,X}-\;G_{5,\phi}+4\;X\;F_4\right)\right)}
 \end{equation}
 gives the target Lagrangian in Eqn.~\eqref{eqn luminal BH}. The two different BH theories described before---with and without disformally coupled photons---are related by a conformal/ disformal transformation in the absence of extra matter. This had been noted through different methods in Ref.~\cite{Babichev:2024kfo}.

\section{Genuine BH branches with suppressed graviton decay}\label{sec Branches with GW decay}

As pointed out before, one of the most interesting features of the quadratic\footnote{In this section we restrict to the quadratic theory, up to $G_4$ and $F_4$, but let us recall that $G_{5}(\phi)$ can be restored using the identity Eqn.~\eqref{eqn:idHorndeski5}.} theory
\begin{align}
L&=L_{BH}\left(G_2,\;G_3,\;G_4,\;F_4\right)+L_{BH_{A}}\;\label{eqn luminal quadratic BH}\\
    L_{BH_{A}}&=-\frac{1}{4}\;G_4\;F_{\mu\nu}F^{\mu\nu}-\frac{1}{2}\;(G_{4,X}+2\;X\;F_4)\;F_{\mu\sigma}F_{\nu}{}^\sigma\;\phi^{;\mu}\;\phi^{;\nu}\;,\label{eqn target quadratic BHl}
\end{align}

is that the tensor and photon speeds coincide on FLRW for arbitrary
$G_4(\phi,X)$ and $F_4(\phi,X)$ wherever both modes propagate.
If the photon is instead minimally coupled, its Lagrangian is
$L_A=-F_{\mu\nu}F^{\mu\nu}/4$ and $c_A=1$. Imposing
$c_g=1$ in that theory gives $F_4=-G_{4,X}/(2X)$ (if $X\ne0$).

The freedom in $F_4$, in the theory~\eqref{eqn luminal quadratic BH} by virtue of the scalar--photon couplings $L_{BH_{A}}$ was used in Ref.~\cite{Babichev:2024kfo} to satisfy the gravitational wave (GW) decay constraint computed in Ref.~\cite{Creminelli:2018xsv}:
\begin{align}
F_4\;\big(4\;G_4+2\;X\;G_{4,X}\big)+2\;X\;G_4\;F_{4,X}=-G_{4,X}^2-G_4\;G_{4,XX} \;.\label{eqn GW decay constraint}
\end{align}
Solving for $F_4$,
\begin{align}
    F_4(\phi,X)=\frac{G_4-2\;X\;G_{4,X}}{4\;X^2}+\frac{K_4(\phi)}{4\;X^2\;G_4}\;, \label{eqn solF4 nonDecay}
\end{align}
where $K_4(\phi)$ is an integration function Ref.~\cite{Babichev:2024kfo}. Within the effective
theory considered in Ref.~\cite{Creminelli:2018xsv},
Eq.~\eqref{eqn GW decay constraint} removes the leading
graviton-decay vertex on the cosmological background.

Nevertheless, it was argued in Ref.~\cite{Babichev:2024kfo} that the theory~\eqref{eqn luminal quadratic BH} with~\eqref{eqn solF4 nonDecay} can be obtained by a conformal/ disformal transformation of a Brans-Dicke type theory with a conformally coupled photon, namely
\begin{align}
L&=L_{BD}\left(G_2,\;G_3,\;G_4(\phi)\right)-\frac{1}{4}\;g_0(\phi,X)\;F_{\mu\nu}F^{\mu\nu}\;.\label{eqn luminal BD}
\end{align}

We determine where the family defined by
Eqs.~\eqref{eqn target quadratic BHl} and \eqref{eqn solF4 nonDecay}
admits a regular disformal map to Eq.~\eqref{eqn luminal BD}.
Throughout this analysis we work locally at $X>0$ and $G_4>0$.

The existence of the different branches of BH will be seen to essentially depend on how the generic form of a scalar function $F_4$---which satisfies the decay constraint~\eqref{eqn solF4 nonDecay}---transforms under a conformal/ disformal transformation of the metric. Using Eqns.~\eqref{eqn transf G4} and~\eqref{eqn transf F4}, the decay constraint transforms as
\begin{align}
     \bar{F}_4=\frac{\bar{G}_4-2\;\bar{X}\;\bar{G}_{4,\bar{X}}}{4\;\bar{X}^2}+\frac{\bar{K}_4(\phi)}{4\;\bar{X}^2\;\bar{G}_4}~~\rightarrow~~F_4=\frac{G_4-2\;X\;G_{4,X}}{4\;X^2}+\frac{C^2\;\bar{K}_4(\phi)}{4\;X^2\;G_4}\;. \label{eqn solF4 nonDecayTransf}
\end{align}
We see that the rhs of Eqn.~\eqref{eqn solF4 nonDecayTransf} takes essentially the same form before and after the field transformation, up to the fact that $\bar{K}_4$ term has been rescaled by a {\it positive} function. Thus we define the transformation of the integration constant as,
\begin{align}
    \bar{K}_4(\phi)~~~~~\rightarrow ~~~~~K_4(\phi)=C^2\;\bar{K}_4(\phi)\;.\label{eqn transf K4}
\end{align}
Equation~\eqref{eqn transf K4} preserves the sign of $K_4$ at each
$\phi$. Thus $K_4<0$, $K_4=0$ and $K_4>0$ define sectors that cannot
be connected by a regular transformation of the form~\eqref{eqn:disformalTildeMetric}.

Consider first the situation where the seed Lagrangian is a BH theory with SVT couplings, given as in Eqn.~\eqref{eqn luminal quadratic BH}-~\eqref{eqn target quadratic BHl}  and $\bar{F}_4$ is given in the form of Eqn.~\eqref{eqn solF4 nonDecay} (in terms of barred functions and $\bar{X}$). In particular, in the notation of the previous sections,  we identify in the seed Lagrangian Eqn.~\eqref{eqn target quadratic BHl},
\begin{equation}
\begin{array}{cc}
    \bar{g}_0=\bar{G}_4\;,~~~~~ & \bar{g}_2=-\frac{1}{2}\;(\bar{G}_{4,\bar{X}}+2\;\bar{X}\;\bar{F}_4)\;.
\end{array}\label{eqn initial gbar toBD}
\end{equation}

The conformal disformal transformation produces new unbarred functions $g_0,\;g_2,\;G_4,\;F_4$ whose general form was given in Eqns.~\eqref{eqn transf G4},~\eqref{eqn transf F4} and ~\eqref{eqn reminder transf g0 g2}.   Now, we ask in which cases it is possible to transform the scalar--vector couplings in Eqn.~\eqref{eqn target quadratic BHl} to be only conformal. This amounts to set the new unbarred function $g_2$ to vanish. Plugging in Eqn.~\eqref{eqn reminder transf g0 g2},
\begin{align}
   g_2(\phi,X) =\frac{1}{2\;C^{1/2}\;\;j\;^{3/2}}\; \Bigg(2 C\, \bar{g}_2\,  + \, D\, \bar{g}_0 \;j \Bigg)&=0\;.\label{eqn condi3}
\end{align}
Now, using Eqns.~\eqref{eqn transf K4},~\eqref{eqn initial gbar toBD},~\eqref{eqn transf G4}, and the definition of $\bar{F}_4$ of the form~\eqref{eqn solF4 nonDecay} we obtain the condition 
\begin{align}
    -\frac{G_4^2+{K}_4}{4\;C\;X\;G_4}&=0\;,
\end{align}
 whose  only nontrivial  solution is
\begin{align}
    G_4(\phi,X)^2+K_4(\phi)=0\;,\label{eqn tobrans}
\end{align}
which {\it can only be satisfied for nonzero $G_4$, if} $K_4(\phi)$ is negative, {\it and} if $G_4$ is only a function of  $\phi$ in the transformed frame. In such a case, with ${K}_4=-G_4(\phi)^2$ in Eqn.~\eqref{eqn solF4 nonDecay} then also the new, unbarred $F_4$ vanishes simultaneously with $g_2$,
\begin{align}
    {F}_4(\phi)&=\frac{1}{4\;{X}^2}\left({G}_4(\phi)+\frac{K_4(\phi)}{{G}_4(\phi)}\right)=0\;,\label{eqn nondecayF4new}
\end{align}
thus recovering a Brans--Dicke type theory, in agreement with Ref. \cite{Babichev:2024kfo}.

All in all, the relation $K_4=-G_4(\phi)^2$ permits to transform the seed BH Lagrangian---with disformally coupled photon---into a Brans--Dicke type theory with conformally coupled photon. Nevertheless, recall that $K_4(\phi)$ is a free integration function in the BH theory. Thus, we see that there are BH theories with $K_4(\phi)>0$ which are genuinely disconnected from Brans--Dicke type theories with a conformally coupled photon. If $K_4(\phi)> 0$ the coefficient of the disformal coupling to the photon cannot be made to vanish. Namely, Eqn.~\eqref{eqn condi3} cannot be satisfied in such a case.

For $K_4<0$ the existence of the Brans--Dicke frame can also be tested by constructing
the transformation explicitly: We now take the barred frame to be Brans--Dicke and use unbarred
quantities for the quadratic beyond-Horndeski theory. Starting with
$\bar F_4=0$ gives after the transformation Eq.~\eqref{eqn transf F4},
\begin{align}
    F_4(\phi,X)&=\frac{D_{,X}\;(G_4-2\;X\;G_{4,X})}{2\;(C+2\;X^2\;D_{,X})}\;,\label{eqn generated F4 from BD}
\end{align}
where the $X$ dependence of $G_4$ proceeds entirely from the combination $j=C-2XD(\phi,X)$; namely, by Eqn.~\eqref{eqn transf G4}
\begin{align}
G_4(\phi,X)=\sqrt{C\;j}\;\bar{G}_4(\phi)\;.\label{eqn transf G4n}
\end{align}
As we know by the invariance of physical observables, the BH term~\eqref{eqn generated F4 from BD} obtained by the transformation of Brans-Dicke theory, must satisfy the decay constraint Eqn.~\eqref{eqn GW decay constraint}. Then, it is clear that the $F_4$ of the form~\eqref{eqn generated F4 from BD} must solve Eqn.~\eqref{eqn GW decay constraint} and thus, it must be a { particular case} of the general solution Eqn.~\eqref{eqn solF4 nonDecay}. Equating~\eqref{eqn generated F4 from BD} and ~\eqref{eqn solF4 nonDecay}, we find that necessarily
\begin{align}
    K_4(\phi)=-\frac{C\;G_4\;(G_4-2\;X\;G_{4,X})}{C+2\;X^2\;D_{,X}}\;.\label{eqn 1f}
\end{align}
The apparent $X$ dependence of the right hand side is a mere illusion, as $G_{4,X}$ also depends on $D_{,X}$. Plugging in the definition of $G_4$ given in Eqn.~\eqref{eqn transf G4n}, and recalling that $K_4=C^2\;\bar{K}_4$, Eqn.~\eqref{eqn 1f} becomes
\begin{align}
\bar{K}_4(\phi)=-\bar{G}_4^2\;.\label{eqn 0f}
\end{align}

\subsection{Stability of the cosmological background against tensor and vector perturbations in BH theories with $K_4
\geq 0$}

On the family of BH theories with suppressed GW decay~\eqref{eqn solF4 nonDecay}, the tensor gradient
coefficient is proportional to $G_4$, and its kinetic coefficient is
proportional to
\begin{equation}
 G_4-2XG_{4,X}-4X^2F_4=-\frac{K_4}{G_4}.
\end{equation}
The photon coefficients have the same dependence. More precisely, $g_0=G_4$ and
$g_0+4Xg_2=-K_4/G_4$.  For $K_4\ne0$ the two squared speeds are
\begin{equation}
 c_g^2=c_A^2=-\frac{G_4^2}{K_4}.
\end{equation}
Thus, for $K_4>0$ both squared speeds are negative, which signals the instability of the cosmological background against tensor and vector perturbations. At $K_4=0$ both
quadratic kinetic terms vanish, and the nonlinear degree count requires
a separate analysis. On the other hand---as expected for the branch connected to Brans--Dicke type theories---for $G_4>0$ and $K_4<0$ both sectors have positive
kinetic and gradient coefficients. This also holds at a zero of
$G_4-2XG_{4,X}$. But at such a zero the Brans--Dicke map is singular.

\section{Conclusions}
\label{sec:Conclusion}

We have studied conformal and disformal transformations of
scalar-vector-tensor theories with second-order equations
of motion. In the vector sector, we considered the
most general parity-even,
$U(1)$-invariant interactions known to date, which are quadratic in the vector field strength. We showed that this seed theory is
not closed under generic $X$-dependent disformal transformations: new
operators containing first and second derivatives of the scalar are
generated, with coefficients fixed by the conformal and disformal factors.
Although the resulting field equations are generally of higher order, the
transformed theory propagates the same number of degrees of freedom as the
seed theory on every regular invertible branch. We also discussed a type of canonical-scalar matter coupling that can be added while leaving the field equations at most second order and therefore, without introducing an  Ostrogradsky ghost.

In analogy with the relation that Horndeski theory holds to Beyond Horndeski, we denoted the theory obtained by a conformal/ disformal transformation of the seed SVT theory as beyond SVT, $L_{\text{bSVT}}$.  This new Lagrangian was summarized  in Eqn.~\eqref{eqnSummary:svt final}.

We derived the quadratic action and
propagation speed of transverse vector perturbations on spatially flat FLRW backgrounds. Despite the many new scalar vector couplings in $L_{\text{bSVT}}$, we verified that the equality of the tensor and vector perturbations' speeds on arbitrary 
FLRW backgrounds requires $G_{5,X}=0$ in the seed theory.

In an effort to bridge many differently looking SVT theories, we showed that the basis of SVT Lagrangians constructed in Ref.~\cite{Mironov:2025dzz}---by generalizations of Kaluza--Klein compactifications---can be mapped to the SVT Lagrangian constructed in \cite{Heisenberg:2018acv}. Nevertheless, to show this equivalence one needs to use four dimensional identities. 

We showed the explicit disformal transformations that map low derivative SVT theories to
frozen-dilaton Kaluza--Klein reductions of five-dimensional Horndeski and
Beyond Horndeski theories. Thereby, we extended the analysis initiated in \cite{Babichev:2024kfo}.

We also revisited quadratic BH theories with a disformally 
coupled photon, with equality of  speeds of tensor and vector modes on FLRW, $c_g=c_A$, and suppressed  graviton decay. As a result we found previously unnoticed branches of theories that have no regular map to Brans--Dicke type theories with conformally coupled photon. More precisely: their general
solution is parametrized by
\begin{equation}
F_4(\phi,X)=\frac{G_4-2XG_{4,X}}{4X^2}
+\frac{K_4(\phi)}{4X^2G_4}\;,
\end{equation}
where $K_4(\phi)$ is a general integration function. A regular local transformation to a Brans--Dicke-type theory with a
conformally coupled photon exists if $K_4<0$  and $G_4-2XG_{4,X}\neq 0$. On the other hand, if $K_4\ge 0$ no such regular map exists for generic nonzero $G_4$. Theories with $K_4> 0$ are genuine BH theories with scalar--photon couplings, with $c_g=c_A$, and suppressed  graviton decay, which have no regular map to Brans--Dicke with a conformally coupled photon. We analyzed the quadratic action for these two BH branches and showed that one necessarily exhibits tensor and vector gradient instabilities, while the other has vanishing tensor and vector kinetic terms in the quadratic action.

\section*{Acknowledgements}

The work of S.M., A.S. and M.V-V. on sections 4 and 5 on this project has been supported by the Russian Science Foundation grant № 24-72-10110,\href{https://rscf.ru/project/24-72-10110/}{  https://rscf.ru/project/24-72-10110/}. The work of P.P. in sections 2 and 3 is supported by
IBS under the project code, IBS-R018-D3. 

\section{Appendix}
\subsection{Relation between Kaluza--Klein compactifications of higher dimensional ST theories and the basis of SVT}\label{secapp connection KK SVT}

We express the four-dimensional operators quadratic in $F_{\mu\nu}$
considered below in the basis of Eq.~\eqref{eqn:svt initial}, using
the conventions for $X$ stated in the introduction. The operators
$V_8,V_9,V_{11},V_{12}$ of Ref.~\cite{Mironov:2025dzz} are quartic
in $F_{\mu\nu}$ and lie outside this comparison.

The following basis Lagrangian was derived as a generalization from the Kaluza-Klein compactification of a 5D Horndeski theory \cite{Mironov:2025dzz}:

\begin{align}
    \mathcal{L}_{SVT_{basis}}=\sum^{33}_{i=1} \lambda_i(\phi,X)\,\,V_i\,,
\end{align} 

where not all $\lambda_i$ are free functions. 

The basis of vertices is as follows:
\begin{align}
    V_{1}&=F_{\alpha \beta } F^{\alpha \beta }\,,& V_{2}&=- F_{\alpha \beta } F^{\alpha \beta } (\nabla_{\gamma }\nabla^{\gamma }\phi\,)\,,& \nonumber\\[1.5ex]
    V_{3}&=F^{\alpha }{}_{\epsilon } \nabla_{\nu}\phi\, \nabla^{\nu}\nabla_{\mu}\phi\, \nabla_{\alpha }F^{\epsilon \mu}\,, & V_{4}& =F_{\delta \epsilon } \nabla_{\nu}\phi\, \nabla^{\nu}\nabla^{\alpha }\phi\, \nabla_{\alpha }F^{\delta \epsilon }\,,& \nonumber \\[1.5ex]
    V_{5}&=- F_{\alpha \beta } F^{\alpha }{}_{\delta } \nabla^{\beta }\phi\, \nabla^{\delta }\phi\, \,,& V_{6}&=- F_{\alpha \beta } F^{\alpha }{}_{\delta } \nabla^{\delta }\nabla^{\beta }\phi\, \,, & \nonumber \\[1.5ex]
    V_{7}&=F_{\alpha \beta } F^{\alpha \beta } \nabla_{\nu}\nabla^{\mu}\phi\, \nabla^{\nu}\phi\, \nabla_{\mu}\phi\, \,,& V_{8}&=- F_{\alpha \beta } F^{\alpha \beta } F_{\epsilon \nu} F^{\epsilon }{}_{\lambda } \nabla^{\nu}\phi\, \nabla^{\lambda }\phi\, \,,\nonumber \\[1.5ex]
    V_{9}&=- F_{\alpha \beta } F^{\alpha }{}_{\delta } F^{\beta }{}_{\nu} F^{\delta }{}_{\lambda } \nabla^{\nu}\phi\, \nabla^{\lambda }\phi\, \,, & V_{10}&=- F_{\alpha \beta } F^{\alpha \beta } R\,, & \nonumber \\[1.5ex]
    V_{11}&=(F_{\alpha \beta } F^{\alpha \beta })^2\,,& V_{12}&=F_{\alpha \beta } F^{\alpha }{}_{\delta } F^{\beta }{}_{\nu} F^{\delta \nu}\,, & \nonumber \\[1.5ex]
    V_{13} &= F_{\alpha \beta } F^{\alpha \beta } (\nabla_{\gamma }\nabla^{\gamma }\phi\,)^2\,, 
	&
	V_{14} &= F_{\alpha \beta } F^{\alpha}{}_{\delta } R \nabla^{\beta }\phi\, \nabla^{\delta }\phi\, \,, \nonumber\\[1.5ex]
	V_{15} &= F_{\alpha \beta } F^{\alpha \beta } \nabla_{\eta }\nabla_{\mu}\phi\, \nabla^{\eta }\nabla^{\mu}\phi\,,
	&
	V_{16} &= F_{\alpha \beta } F^{\alpha}{}_{\delta } \nabla_{\nu}\nabla^{\beta }\phi\, \nabla^{\nu}\phi\, \nabla^{\delta }\phi\,, \nonumber
\end{align}

 \begin{align}
   	V_{17} &= F_{\alpha \beta } F^{\alpha}{}_{\delta } (\nabla_{\gamma }\nabla^{\gamma }\phi\,) \nabla^{\delta }\nabla^{\beta }\phi\,,
	&
	V_{18} &= F_{\delta \epsilon } (\nabla_{\gamma }\nabla^{\gamma }\phi\,) \nabla_{\alpha }F^{\delta \alpha } \nabla^{\epsilon }\phi\, \,, \nonumber\\[1.5ex]
	V_{19} &= F_{\alpha \beta } F^{\alpha}{}_{\delta } \nabla_{\nu}\nabla^{\beta }\phi\, \nabla^{\nu}\nabla^{\delta }\phi\,,
	&
	V_{20} &= F_{\alpha \beta } F_{\gamma \delta } R^{\alpha \gamma } \nabla^{\beta }\phi\, \nabla^{\delta }\phi\, \,, \nonumber\\[1.5ex]
	V_{21} &= - F_{\delta \epsilon } \nabla_{\alpha }F^{\delta \alpha } \nabla^{\epsilon }\phi\, \,,
	&
	V_{22} &= - F_{\delta \epsilon } \nabla_{\alpha }F^{\alpha \mu} \nabla^{\delta }\phi\, \nabla^{\epsilon }\nabla_{\mu}\phi\, \,,
 \\[1.5ex]
	V_{23} &= F_{\alpha \beta } F_{\gamma \delta } \nabla^{\gamma }\nabla^{\alpha }\phi\, \nabla^{\delta }\nabla^{\beta }\phi\,,
	&
	V_{24} &= F_{\delta \epsilon } \nabla_{\alpha }F^{\delta \eta } \nabla^{\epsilon }\phi\, \nabla_{\eta }\nabla^{\alpha }\phi\, \,, \nonumber\\[1.5ex]
	V_{25} &= F_{\delta \epsilon } \nabla_{\nu}\phi\, \nabla^{\nu}\nabla^{\epsilon }\phi\, \nabla_{\alpha }F^{\delta \alpha }\,,
	&
	V_{26} &= F_{\alpha \beta } F^{\alpha}{}_{\delta } (\nabla_{\gamma }\nabla^{\gamma }\phi\,) \nabla^{\beta }\phi\, \nabla^{\delta }\phi\,, \nonumber\\[1.5ex]
	V_{27} &= F_{\alpha \beta } F_{\gamma \delta } \nabla^{\beta }\phi\, \nabla^{\gamma }\nabla^{\alpha }\phi\, \nabla^{\delta }\phi\, \,,
	&
	V_{28} &= - F_{\alpha \beta } F^{\alpha}{}_{\delta } R^{\beta \delta }\,, \nonumber\\[1.5ex]
	V_{29} &= - F_{\alpha \beta } F_{\gamma \delta } R^{\alpha \gamma \beta \delta }\,,
	&
	V_{30} &= - F_{\alpha \beta } F^{\alpha}{}_{\delta } (\nabla_{\gamma }\nabla^{\gamma }\phi\,)^2 \nabla^{\beta }\phi\, \nabla^{\delta }\phi\,, \nonumber\\[1.5ex]
	V_{31} &= - F_{\alpha \beta } F^{\alpha}{}_{\delta } \nabla^{\beta }\phi\, \nabla^{\delta }\phi\, \nabla_{\eta }\nabla_{\mu}\phi\, \nabla^{\eta }\nabla^{\mu}\phi\,,
	&
	V_{32} &= F_{\alpha \beta } F_{\gamma \delta } \nabla_{\nu}\nabla^{\alpha }\phi\, \nabla^{\nu}\nabla^{\gamma }\phi\, \nabla^{\beta }\phi\, \nabla^{\delta }\phi\, \,, \nonumber\\[1.5ex]
	V_{33} &= - F_{\alpha \beta } F_{\gamma \delta } (\nabla_{\eta }\nabla^{\eta }\phi\,) \nabla^{\beta }\phi\, \nabla^{\gamma }\nabla^{\alpha }\phi\, \nabla^{\delta }\phi\,.\nonumber
\end{align}

We first reduce the six combinations
$\mathcal L_1,\mathcal L_2,\mathcal L_3,\mathcal L_6,\mathcal L_7,
\mathcal L_{10}$ displayed below. The algebraic coupling
$\lambda_5 V_5$ will be included directly in the final dictionary.

\begin{align}
\mathcal{L}_{1}&=V_{1}  \lambda_{1}\,,\\ & \nonumber \\
\mathcal{L}_{2}&=(V_{2}+4 V_{21}) \lambda_{2}+(2 V_{26}-2 V_{27})\lambda_{2,X}\,,
\end{align}
\begin{align}
\mathcal{L}_{3}&=\Bigg(\frac{V_{14}}{2}-V_{17}-2 V_{18}+V_{19}-V_{20}-2 V_{22}+V_{23}+2 V_{24}+V_{25}+V_{3}\Bigg) \lambda_{3}\nonumber\\&
+(-\tfrac12 V_{30}+\tfrac12 V_{31}+V_{32}+V_{33}) \lambda_{3,X}+(-V_{26}+V_{27}+V_{16}) \lambda_{3,\phi}\,,\\ & \nonumber \\
\mathcal{L}_{6}&=(V_{6}+2 V_{21}) \lambda_{6}+(V_{26}-V_{27}) \lambda_{6,X}\,,
\end{align}
\begin{align}
\mathcal{L}_{7}&=(2 V_{26}-2 V_{27}-4 V_{16}+V_{7}) \lambda_{7}\,,\\ & \nonumber \\
\mathcal{L}_{10}&=(-4 V_{28}+2 V_{29}+V_{10}) \lambda_{10}+(-V_{13}+V_{15}+4 V_{17}-4 V_{19}-2 V_{23}) \lambda_{10,X}\,
\end{align}

Obviously, $\mathcal{L}_1$ is simply a Maxwell-type term.
The remaining Lagrangians require a series of transformations and integration by parts to bring them to the form Eqn.~\eqref{eqn:svt initial}. Here, $\simeq$ denotes equality up to a total derivative. 

Let us start with the ones linear in second derivatives. The first of these is $\mathcal{L}_2$; after applying transformations and integrating by parts, we obtain:

	\begin{flalign}
\mathcal{L}_2 &\simeq 4 \left(\,\lambda_{2} +\lambda_{2,X}\,X \right) \phi^{;\alpha \beta} \tilde{F}_{\alpha}\,^{\gamma} \tilde{F}_{\beta \gamma}+ \lambda_{2,\phi} \left(2\,X \tilde{F}^{\alpha \beta} \tilde{F}_{\alpha \beta}+4\,\phi^{;\alpha} \phi^{;\beta} \tilde{F}_{\alpha}\,^{\gamma} \tilde{F}_{\beta \gamma}\right)\\
&+2 \lambda_{2,X}\,\phi^{;\alpha} \phi^{;\beta} \phi^{;\gamma \delta} \tilde{F}_{\gamma \alpha} \tilde{F}_{\delta \beta}\;.
	\end{flalign}

The next Lagrangian linear in second derivatives is $\mathcal{L}_6$, which does not differ much from $\mathcal{L}_2$:

\begin{flalign}
\mathcal{L}_6 &\simeq \left(\lambda_{6}+2 \lambda_{6,X}\,X \right)\phi^{;\alpha \beta} \tilde{F}_{\alpha}\,^{\gamma} \tilde{F}_{\beta \gamma}+\lambda_{6,\phi} \left(X \tilde{F}^{\alpha \beta} \tilde{F}_{\alpha \beta}+2\,\phi^{;\alpha} \phi^{;\beta} \tilde{F}_{\alpha}\,^{\gamma} \tilde{F}_{\beta \gamma}\right)\nonumber\\
&+\lambda_{6,X}\,\phi^{;\alpha \beta} \phi^{;\gamma} \phi^{;\delta} \tilde{F}_{\alpha \gamma} \tilde{F}_{\beta \delta}
\end{flalign}

And the final Lagrangian linear in second derivatives is $\mathcal{L}_7$:

\begin{flalign}
\mathcal{L}_7 = 4 \lambda_{7} X\,\phi^{;\alpha \beta} \tilde{F}_{\alpha}\,^{\gamma} \tilde{F}_{\beta \gamma}+2 \lambda_{7}\,\phi^{;\alpha \beta} \phi^{;\gamma} \phi^{;\delta} \tilde{F}_{\alpha \gamma} \tilde{F}_{\beta \delta}
\end{flalign}

Thus, we are left with two more Lagrangians that are non-linear in higher derivatives — $\mathcal{L}_{3}$ and $\mathcal{L}_{10}$. Let us begin with $\mathcal{L}_{10}$ as the simpler case. It turns out that simply rewriting this expression in terms of $\tilde{F}_{\alpha \beta}$ simplifies it to:

\begin{flalign}
\mathcal{L}_{10} = 2 \lambda_{10}\,R^{\alpha \beta \gamma \delta} \tilde{F}_{\alpha \gamma} \tilde{F}_{\beta \delta}+2 \lambda_{10,X}\,\phi^{;\alpha \beta} \phi^{;\gamma \delta} \tilde{F}_{\alpha \gamma} \tilde{F}_{\beta \delta}.
\end{flalign}

To reduce $\mathcal L_3$ we use the generalized Kronecker delta
$\delta^{a_1\ldots a_5}_{b_1\ldots b_5}
=5!\,\delta^{[a_1}_{b_1}\cdots\delta^{a_5]}_{b_5}$.
Antisymmetrization over five indices vanishes in four dimensions.
In particular,
\begin{align}
 0&=\delta^{abcde}_{ijklm}\,
 R_{ab}{}^{ij}\,\tilde F_c{}^k\,\tilde F_d{}^l\,
 \phi_{;e}\phi^{;m},\\
 0&=\delta^{abcde}_{ijklm}\,
 \phi_{;a}{}^{;i}\phi_{;b}{}^{;j}\phi_{;c}\phi^{;k}
 \tilde F_d{}^l\tilde F_e{}^m .
\end{align}

After applying these, $\mathcal{L}_3$ simply reduces to:

\begin{flalign}
\mathcal{L}_3 \simeq \lambda_{3}\,R^{\alpha \beta \gamma \delta} X \tilde{F}_{\alpha \gamma} \tilde{F}_{\beta \delta}+\phi^{;\alpha \beta} \phi^{;\gamma \delta} \left(\lambda_{3}+X \lambda_{3,X}\right) \tilde{F}_{\alpha \gamma} \tilde{F}_{\beta \delta}+\lambda_{3,\phi} \tilde{F}^{\gamma \alpha} \tilde{F}^{\beta \delta} \phi_{;\alpha} \phi_{;\beta \gamma} \phi_{;\delta}
\end{flalign}

Finally, $V_5=-F^\mu{}_{\rho}F^{\nu\rho}\phi_{;\mu}\phi_{;\nu}$.
Including $\lambda_5V_5$ alongside the six combinations reduced above
gives the following four-dimensional coefficients.

\begin{flalign}
&-\dfrac{1}{4}g_0 = \lambda_1+2X\lambda_{2,\phi}+X\lambda_{6,\phi},\\
&g_2=4\lambda_{2,\phi}+2\lambda_{6,\phi}-\lambda_5,\\
&w_1=4\left(\lambda_2+X\lambda_{2,X}\right)+\lambda_6+2X\lambda_{6,X}+4X\lambda_7,\\
&w_2=2\lambda_{2,X}+\lambda_{6,X}+2\lambda_7+\lambda_{3,\phi},\\
&w_3=2\lambda_{10}+X\lambda_3.
\end{flalign}

\bibliographystyle{JHEPmod}
\bibliography{main.bib}

\end{document}